\documentclass[10pt,letterpaper]{article}
\pdfoutput=1

\usepackage[T1]{fontenc}
\usepackage[utf8]{inputenc}
\usepackage{amsmath}
\usepackage{newtxtext}
\usepackage{newtxmath}
\usepackage{CJKutf8}
\DeclareUnicodeCharacter{2212}{\ensuremath{-}}
\DeclareUnicodeCharacter{03B1}{\ensuremath{\alpha}}
\DeclareUnicodeCharacter{03B2}{\ensuremath{\beta}}
\DeclareUnicodeCharacter{03B4}{\ensuremath{\delta}}
\DeclareUnicodeCharacter{03B5}{\ensuremath{\varepsilon}}
\DeclareUnicodeCharacter{03C3}{\ensuremath{\sigma}}
\DeclareUnicodeCharacter{03C4}{\ensuremath{\tau}}
\DeclareUnicodeCharacter{2264}{\ensuremath{\leq}}
\DeclareUnicodeCharacter{2265}{\ensuremath{\geq}}
\DeclareUnicodeCharacter{2248}{\ensuremath{\approx}}
\DeclareUnicodeCharacter{2192}{\ensuremath{\rightarrow}}
\DeclareUnicodeCharacter{00B2}{\textsuperscript{2}}
\DeclareUnicodeCharacter{00B3}{\textsuperscript{3}}
\DeclareUnicodeCharacter{2074}{\textsuperscript{4}}
\DeclareUnicodeCharacter{2075}{\textsuperscript{5}}
\DeclareUnicodeCharacter{2076}{\textsuperscript{6}}
\DeclareUnicodeCharacter{2077}{\textsuperscript{7}}
\DeclareUnicodeCharacter{2078}{\textsuperscript{8}}
\DeclareUnicodeCharacter{2079}{\textsuperscript{9}}
\DeclareUnicodeCharacter{2070}{\textsuperscript{0}}
\DeclareUnicodeCharacter{207B}{\textsuperscript{\ensuremath{-}}}
\DeclareUnicodeCharacter{2001}{\quad}
\DeclareUnicodeCharacter{2004}{\,}
\DeclareUnicodeCharacter{2005}{\,}
\DeclareUnicodeCharacter{2009}{\,}
\DeclareUnicodeCharacter{200A}{\,}
\DeclareUnicodeCharacter{200B}{}
\DeclareUnicodeCharacter{2011}{-}
\DeclareUnicodeCharacter{2002}{\enspace}
\DeclareUnicodeCharacter{2003}{\quad}

\usepackage[letterpaper,top=1in,bottom=1in,left=1.5in,right=1.5in,footskip=0.45in]{geometry}
\usepackage[skip=6pt plus 1pt,indent=0pt]{parskip}
\usepackage{titlesec}
\titleformat{\section}{\normalfont\large\bfseries}{\thesection}{0.6em}{}
\titleformat{\subsection}{\normalfont\normalsize\bfseries}{\thesubsection}{0.6em}{}
\titlespacing*{\section}{0pt}{12pt plus 3pt minus 2pt}{4pt}
\titlespacing*{\subsection}{0pt}{10pt plus 2pt minus 2pt}{3pt}
\usepackage{enumitem}
\setlist{topsep=0pt,itemsep=3pt,parsep=0pt}

\usepackage{graphicx}
\usepackage{placeins}
\usepackage{array}
\usepackage{calc}
\usepackage{longtable}
\usepackage{booktabs}
\usepackage[font=small,labelsep=colon,skip=6pt]{caption}
\AtBeginDocument{\setlength{\LTcapwidth}{\linewidth}}
\usepackage{cite}
\usepackage{xcolor}
\usepackage{xurl}
\usepackage[hidelinks]{hyperref}
\hypersetup{
  pdftitle={Distillation, Organizational Weakness, and the Lag of Chinese AI Developers: ByteDance as a Case Study},
  pdfauthor={Garrett Xu, Zi Cheng Huang}}

\DeclareRobustCommand{\zh}[1]{\begin{CJK}{UTF8}{gbsn}#1\end{CJK}}

\title{Distillation, Organizational Weakness, and the Lag of Chinese AI Developers: ByteDance as a Case Study}
\date{}
\makeatletter
\renewcommand{\@maketitle}{%
  \null\vskip 0.25in
  \hrule height 1pt \vskip 14pt
  {\centering\LARGE\bfseries\@title\par}
  \vskip 12pt \hrule height 1pt \vskip 20pt
  {\centering{\large \textbf{Garrett Xu}\textsuperscript{1}\textbf{, Zi Cheng Huang}\textsuperscript{2}\par}
  \vskip 3pt{\textsuperscript{1}garrett\_xu@brown.edu, \textsuperscript{2}ZiChengCaoHuang@gmail.com\par}}
  \vskip 8pt}
\makeatother

\begin{document}
\maketitle
\thispagestyle{empty}

\begin{abstract}
Between February and September 2026, US AI companies and government agencies accused eight Chinese AI developers of distillation --- which is the training, often without permission, of one model on outputs collected from stronger, existing US models. We use ByteDance as a baseline of comparison with the accused developers to understand distillation's effect, given ByteDance, a well-resourced Chinese developer, reportedly bans distillation in its development. ByteDance's flagship models are yet to be scored on Epoch's Capabilities Index (ECI); instead, we estimated their ECI scores from ByteDance's own published benchmark tables. We first subtract 4.04 ECI points from the estimated scores of ByteDance's flagship models, the average amount by which developers' own tables overstated 14 Chinese models relative to Epoch's ECI scores. Accounting for this correction, ByteDance's 2026 flagship models trail the best US models by as much as the accused developers' models from the same months.

Though ByteDance appears to have more compute, which should in theory put ByteDance 1 to 3.6 months ahead of DeepSeek, ByteDance trails the US frontier by about as much as DeepSeek does. We frame the explanation as either (1) distillation gave DeepSeek about as many months as ByteDance's extra compute is worth given ByteDance did not distill, or (2) ByteDance's internal, organizational weakness cost them their theoretical lead, or a combination of both. On estimating distillation's benefit alone, we compare the accused developers' 2025 and 2026 models with US models that had comparable training compute and release date and found that the accused developers' models scored about 2.6 to 4.5 months higher (95\% upper limits 5.0 and 6.4 months). If all of that advantage came from distillation, distillation would be worth a few months --- enough to explain why ByteDance is not ahead of DeepSeek.
\end{abstract}

\section{Introduction}\label{sec:1}

On 23 February 2026, Anthropic reported that DeepSeek, Moonshot and MiniMax had generated ``over 16 million exchanges with Claude through approximately 24,000 fraudulent accounts'' to train their own models \cite{anthropic2026b}. Anthropic's September 2026 report identified seven Chinese developers and attributed more than 151 million exchanges with Claude between May and July 2026 to Alibaba alone \cite{anthropic2026a}. On 22 July 2026, White House science adviser Michael Kratsios wrote, ``We have information that Moonshot AI distilled Anthropic's Fable for the development of its K3 model'' \cite{kratsios2026}. The same day, Treasury Secretary Scott Bessent wrote that sanctions and Entity List designations ``will be on the table'' for Chinese firms whose distillation campaigns amount to theft of intellectual property \cite{bessent2026}. On 8 September 2026, the NSA, CISA and FBI issued a joint advisory that named six Chinese companies and stated that ``distillation is not a supplement to these companies' AI model development, but the critical core of it'' \cite{national2026}. The eight companies that have been accused by US companies and US agencies between February and September include: Moonshot, DeepSeek, Z.ai, Alibaba, MiniMax, SenseTime, StepFun and Xiaomi. We will refer to these eight developers throughout this paper as the accused developers.

The White House memorandum on distillation (NSTM-4, April 2026) says that models built from outputs collected from US models ``do not replicate the full performance of the original'' \cite{white2026}. The memorandum adds that such models ``enable foreign actors to release products that appear to perform comparably on select benchmarks at a fraction of the cost'' \cite{white2026}. Bills in both chambers of Congress would provide for export controls and sanctions against developers found to have illicitly distilled US models \cite{kelley2026,s2026}. Historically, since 2023, Epoch AI estimates that Chinese models have trailed the US frontier (i.e. the best US models) by about seven months \cite{emberson2023}. Thus, ``the critical core'' as stated by the NSA, CISA and FBI implies that distillation counterfactually decreases the lag Chinese models have against the US frontier they would otherwise have by default. By how much distillation would materially decrease lag, however, is unspecified by the advisory. Nathan Lambert, executive director of Trillium Labs, expects that ``without distillation, the gap would be fairly similar'' \cite{lambert2026a}. JS Denain of Epoch AI, speaking personally, guessed that stopping distillation might widen the gap ``from like six to nine maybe'' months \cite{lambert2026a}. Anson Ho of Epoch AI guesses, with low confidence, that distillation does not get compute-poor developers, a group he says includes Chinese AI companies, ``all the way to covering a 10x compute gap'' but that ``probably it narrows the gap several times'' \cite{ho2026}. Tarun Chhabra, Anthropic's head of national security policy, said in July 2026 that without distillation the US lead of six to nine months could have been a year to 18 months \cite{south2026}.

We estimate how much distillation improved the accused developers' models by comparing them with ByteDance, a Chinese developer that, by press accounts, did not distill. ByteDance is one of the best-resourced Chinese AI developers, with 2026 capital expenditure reported at more than 200 billion yuan \cite{feng2026}. The Information and Guixingren report that ByteDance forbids its researchers to train on other companies' model outputs \cite{luo2026a,osawa2026}. In the 21 accuser and government documents we parsed through, ByteDance is not identified as potentially partaking in actions of distillation. ByteDance's own model card reports Seed 2.1 Pro ahead of OpenAI's GPT-5.5 on about half of the card's benchmark rows \cite{seed2026a}. The 2026 Stanford AI Index concluded that the US--China gap ``has effectively closed'', using Arena ratings in which a preview of ByteDance's Seed 2.0 was the top Chinese model in March 2026 \cite{arena2026,stanford2026}. Without a correction for self-reporting, ByteDance's benchmark tables would place ByteDance's 2026 models about three months ahead of the accused developers' models from the same months, although ByteDance says it does not distill.

Differences between ByteDance's lag and the lag of accused developers relative to the US frontier may also be explained by a second possible explanation besides distillation, which we call organizational weakness. By organizational weakness we are referring to any such negative attribute of an organization (e.g. poor structure and leadership, failed training runs, or misguided decisions) that materially decreases the capability gains a given developer would have otherwise extracted from its available compute and staff. For example, Meta and Google had both trailed competitors (Anthropic and OpenAI, respectively) that used less compute than they owned, in which Mark Zuckerberg, chief executive of Meta, is reported to have attributed Meta's 2025 lag to how he organized the team. In Google's case, Gemini 1.0 Pro trailed OpenAI's GPT-4 in 2023 despite Google owning three times the compute that OpenAI used (Section~\ref{sec:6.2}). The question this paper aims to answer can therefore be framed in this way: by how much can ByteDance's lag be explained by distillation, and by how much can it be explained by organizational weakness.

We use three kinds of evidence. First, we measure how far ByteDance trails the US frontier under every estimate of its models' capability that we consider defensible, including two lower scenarios in the absence of an Epoch Capabilities Index score for its flagship models (Section~\ref{sec:4}). Second, we circumstantially quantify organizational weakness to months of lag by comparing compute with capability by public data (e.g. between Meta and Anthropic) and by compiling what has been reported about ByteDance's organization (Section~\ref{sec:6}). Third, we estimate distillation's benefit in isolation by excluding ByteDance in our calculations and instead evaluating the capability gains the accused developers' models get per unit of training compute (Section~\ref{sec:7}).

We also compare ByteDance with DeepSeek --- the way we compare Meta with Anthropic in Section~\ref{sec:6} --- primarily because DeepSeek's compute is the best documented among the accused developers with Epoch AI rating its training-compute estimates for the three DeepSeek models in Section~\ref{sec:6.3} as confident or likely \cite{epoch2026b}, and because an estimate of DeepSeek's chips is also available \cite{patel2025}. To compare two developers with different amounts of compute, we first convert the differences in compute into months of US progress based on historical trends between training compute and ECI scores across models released from 2024 to 2026 which amounts to 5.5 months per tenfold of training-compute (Section~\ref{sec:5.5}). We then measure how far a developer falls short of where its compute would otherwise put it. For example, if one developer has enough extra compute to be 3 months ahead of another, but the two still trail the US frontier by the same amount, we say the first developer is 3 months behind the second after allowing for compute. In theory, ByteDance has more compute than DeepSeek and should thereby be ahead of DeepSeek, yet after correction (Section~\ref{sec:6.3}) the two trail the US frontier by about as much as each other, so either distillation helped DeepSeek, organizational weakness held ByteDance back, or both. Because lags alone cannot separate the two, we also test whether the accused developers' models are more capable than US models with the same training compute and release date, as they should be if distillation added capability (Section~\ref{sec:7}).

\begin{figure}[tbp]
\centering
\includegraphics[width=1.000\linewidth]{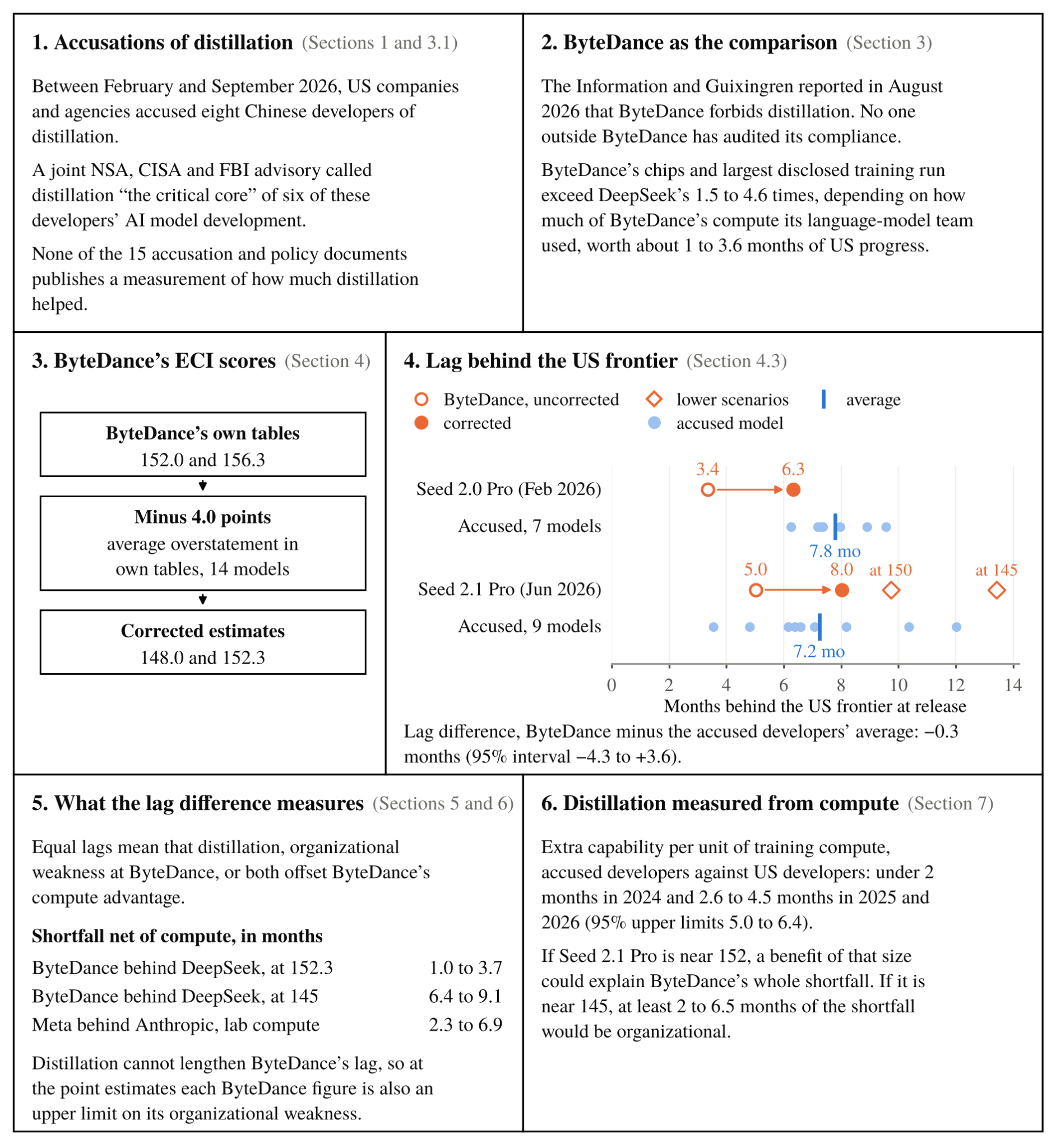}

\caption[]{Summary of the paper. After a 4.0-point correction for ByteDance's self-reported scores, ByteDance's 2026 flagship models trail the US frontier by about as much as models released by accused developers during the same months studied (Panel 4). Panel 5 compares ByteDance's gap behind DeepSeek after allowing for compute with Meta's gap behind Anthropic after allowing for compute, and Panel 6 measures distillation's benefit as estimated from capability per unit of compute. US frontier represents the highest ECI (Epoch Capabilities Index) score among US models released by a given date. Lag is calculated by the ECI points by which a model trails the US frontier on its release date, divided by 1.35 points per month, the average rate at which the US frontier rose over 2024--2026. The models of accused developers in Panel 4 represent models that have set a new high ECI score for their developer and were released within 60 days of each ByteDance model. The lower scenarios set Seed 2.1 Pro's true ECI at 150 or 145 (Section~\ref{sec:4.6}). In Panel 5, the ranges run across measures of compute or across Meta's releases, and the comparison with DeepSeek has a standard error of about 2.7 months. The estimate of about 2 to 6.5 months of organizational weakness at a true score of 145 assumes that Chinese developers that do not distill get about as much capability from their compute as US developers (Section~\ref{sec:7.2}). This comparison assumes that ByteDance did not distill during any part of training, though this assumption remains unconfirmed and has not been audited. Data represented in Figure~\ref{fig:1} cuts off on 1 November 2026, and the paper covers events up to that date.}\label{fig:1}

\end{figure}

We make seven findings, which Figure~\ref{fig:1} summarizes.

\begin{itemize}
\item
  None of the 15 accusation and policy documents of February to September 2026 publishes a measurement of how much outputs collected from US models improved any Chinese model (Appendix~\ref{app:A}, Table~\ref{tab:3}). None of the 21 accuser and government documents we searched names ByteDance (Appendix~\ref{app:A}).
\item
  Benchmark tables on model capabilities from Chinese developers are typically overstated. Our calculations across 14 Chinese models comparing the ECI scores we estimated from their model cards with Epoch's ECI scores revealed an overstatement of 4.04 points on average (SD 1.41). 4.04 points corresponds to about three months of progress at the US frontier (Section~\ref{sec:4.2}).
\item
  Correcting for the average 4.04 points overstatement, ByteDance's Seed 2.0 Pro and Seed 2.1 Pro trail the US frontier by approximately 6.3 and 8.0 months, respectively. We compare each ByteDance model with the accused developers' new-best models (models that set a new high ECI score for their developer) released within 60 days before or after it. The lag difference, which is ByteDance's lag minus the average lag of those models, is −0.3 months (standard error 2.0 months; Section~\ref{sec:4.3}). On average, ByteDance's two models trail the US frontier by about 7.2 months, 0.3 months less than the accused developers' models.
\item
  If ByteDance did not distill, distillation shortened the accused developers' lag to the US frontier by at most 3.0 to 3.6 months more than ByteDance's non-distillation advantages that shortened its lag (one-sided 95\%). However, because only two ByteDance models are available for evaluation, this paper has limited statistical power and can reliably detect a difference between distillation's benefit and ByteDance's non-distillation advantages only if that difference is 5.6 months or larger (80\% power; Section~\ref{sec:5.2}).
\item
  ByteDance's extra compute (compared to DeepSeek) should put it about 1 to 3.6 months ahead, but Seed 2.1 Pro trails the US frontier by 0.1 months more than DeepSeek's models from the same months. ByteDance is therefore about 1.0 to 3.7 months (standard error about 2.7 months) behind where its compute should put it relative to DeepSeek. Meta trailed Anthropic in 2025 and 2026 by 2.3 to 6.9 months more than the compute that Meta's AI lab used would predict (Section~\ref{sec:6}).
\item
  When we fixed for the same training compute and release date, the accused developers' 2025 and 2026 models scored, on average, 2.6 to 4.5 months of US progress higher depending on which US models were used as reference (95\% intervals −0.5 to 5.0 and 1.5 to 6.4 months) (Section~\ref{sec:7.1}). This is relevant towards understanding the extent of gain from distillation in isolation.
\item
  At the 4.04-point correction (152.3 ECI), a distillation benefit the accused developers receive of 2.6 to 4.5 months --- given the accused developers did distill and that ByteDance did not distill --- would be enough to explain why ByteDance is 1.0 to 3.7 months behind where its compute should put it, relative to DeepSeek. If Seed 2.1 Pro's true score is about 145 ECI, ByteDance's lag from the accused developers relative to the US frontier would put organizational weakness as accounting for 2 to 6.5 months (standard error about 3 months), about as much as Meta's gap behind Anthropic (2.3 to 6.9 months) after allowing for the compute its AI lab used (Sections~\ref{sec:6.3} and \ref{sec:7.2}).
\end{itemize}

\section{Background}\label{sec:2}

In the original sense of the term, knowledge distillation trains a student model to match the full output probabilities of a teacher model \cite{hinton2015}. In this paper, and in the 2026 accusations, distillation refers to collecting text generated by another company's model through its API, usually against their terms of service, to train on. Training on a stronger model's outputs is common in the industry: Elon Musk testified in April 2026 that xAI had ``partly'' distilled OpenAI's models \cite{fernholz2026}. The 2026 accusations against the accused developers maintain that Chinese developers had obtained outputs through fraudulent means against US developers' terms of service. For example, Anthropic's report says that outputs collected from Claude, including step-by-step reasoning traces and records of agentic tasks, were used as fine-tuning data for the Chinese developers' own models; Claude was also used to grade those models' answers \cite{anthropic2026a,anthropic2026b}. According to the accusers, the accused developers collected these outputs through fraudulent accounts, often reached through proxy services and routers that pool many accounts behind one API \cite{anthropic2026b,national2026}. Anthropic says that the labs used commercial proxy services that resell access to Claude and run ``hydra cluster'' architectures, which are networks of fraudulent accounts that spread traffic across Anthropic's API and third-party cloud platforms \cite{anthropic2026b}. In one case, a single proxy network managed more than 20,000 fraudulent accounts at once \cite{anthropic2026b}. OpenAI says it observed accounts associated with DeepSeek employees developing methods to reach its models through ``obfuscated third-party routers'' \cite{openai2026a}.

Published experiments have shown that training on a stronger model's outputs greatly improves targeted skills, such as competition mathematics and agentic coding, but improves general capabilities, such as factual knowledge, little. In DeepSeek's R1 report, fine-tuning the Qwen2.5-32B base model on about 800,000 examples curated with DeepSeek-R1 resulted in an American Invitational Mathematics Examination (AIME) 2024 score of 72.6 \cite{deepseekai2025}; when DeepSeek instead trained that same base model with large-scale reinforcement learning (RL) without DeepSeek-R1's outputs, the model scored 47, about 35\% lower. ByteDance's own reinforcement-learning methods later raised the same base model to a score of 60.4 without distilled data, as ByteDance maintains, and closed about half of the gap between 47 and the distilled model's 72.6 \cite{yu2025,yue2025}. In another example, the SWE-smith study, fine-tuning Qwen2.5-Coder-32B-Instruct on 5,016 coding-task trajectories generated by Claude 3.7 Sonnet raised its SWE-bench Verified score from 6.8\% to 40.2\%; Claude 3.7 Sonnet scored 58.2\% itself \cite{yang2025}. An earlier study on imitation models corroborates this observation that transfer of factual knowledge seems to be weak in teacher-student distillation \cite{gudibande2024}.

Converted into ECI points with Epoch's slope for the OTIS Mock AIME benchmark, which we use as a stand-in for AIME 2024, the DeepSeek-R1 experiment implies that distillation added about 4.9 points over DeepSeek's reinforcement-learning result on the same base model and about 2.5 points over ByteDance's, or about 3.6 and 1.8 months of US progress on that one benchmark. The bump on the full ECI would be smaller, given that general capability (e.g. factual knowledge) transfers weakly from student-teacher distillation. There's also this additional variable where total ECI gain depends on what, and to the extent of how good, a developer's alternative to distillation is.

Distillation is more efficient when a teacher model scores, token by token, text that the student model generated, which requires access to the teacher model's next-token probabilities \cite{agarwal2024,lu2025}. Additionally, a student model learns more from a teacher model when it has access to its full, unredacted reasoning as opposed to a summary of it. In an experiment that Anthropic published on 12 October 2026, a pretrained Claude model trained on Claude Opus 4.8's transcripts scored 80.4\% on SWE-bench Verified when the transcripts kept the teacher model's full reasoning and 71.8\% when the reasoning was summarized \cite{anthropic2026e}. Several large US developers have hidden or summarized their models' raw reasoning traces; OpenAI and Google have done so since September 2024 and May 2025, respectively \cite{mallick2025,openai2024}. Anthropic shows users only a summary of Claude's reasoning \cite{anthropic2026e}, and its documentation says that Claude Fable 5.1 never returns raw chain of thought to any account \cite{anthropic2026f}. For API accounts created on or after 31 August 2026, Anthropic also prevents edits to Claude Fable 5.1's prior context, which Anthropic says makes it harder for distillers to extract Claude's protected reasoning \cite{anthropic2026e,anthropic2026f}. Weaker models from the same provider have previously been shown to write out the intentionally hidden reasoning in the encrypted reasoning blocks that Anthropic's, OpenAI's, and Google's APIs return \cite{panfilov2026}. Anthropic's September 2026 report says that Moonshot and DeepSeek extracted Claude's hidden reasoning by a similar method, saving the reasoning signature from one response and asking Claude in a new session to convert it back into full reasoning \cite{anthropic2026a}.

A way to judge whether accused developers could have substantially benefited from distillation is to compare the amount of data they reportedly collected with the amount of data that produced large capability gains in published experiments. In many such cases, large capability gains from distillation came from as few as about 5,000 training examples --- the 5,016 coding trajectories used in SWE-smith \cite{yang2025} --- and as many as 800,000 examples, roughly 4 to 6 billion tokens, which DeepSeek generated with its own R1 model to transfer R1-level reasoning to a 32-billion-parameter Qwen model \cite{erdil2025,ho2026}. Pertaining to the 2026 extraction campaign accusations, the accused developers were reported to have collected between 10\textsuperscript{5} and 2 × 10\textsuperscript{8} exchanges in total, each representing a single prompt elicited from a US model and its corresponding response it returned; 150,000 exchanges were attributed to DeepSeek in Anthropic's February report and 151 million were attributed to Alibaba in its September report, for example \cite{anthropic2026a,anthropic2026b}. Given each accused developer with a reported count collected at least as much data as some published experiments needed for large gains, the number of exchanges in an extraction campaign does not by itself measure how much extraction improved a model. Fine-tuning on distilled data uses little compute. Post-training took 0.18\% of DeepSeek-V3's GPU-hours, and DeepSeek-V3.2's post-training budget was ``exceeding 10\% of the pre-training cost'' \cite{deepseekai2024,deepseekai2025a}. The capability that distilled data during RL adds nonetheless exceeds what a developer can gain with much more compute of its own, as the R1 experiment above shows; any compute that distillation saves in experimentation during development remains unmeasured, however \cite{denain2026a}.

Distillation can mechanically uplift a model's capability or lower its development cost in three ways. First, distillation can substantially decrease the time spent on reinforcement-learning environments (tasks with automated grading), that is through lengthy, trial-and-error rollouts. Absent distillation, for example, developers spend much effort searching for certain RL environments and building appropriately difficult tasks to optimize model improvement by rewarding correct answers on tasks that a model solves sometimes \cite{denain2026,lu2025}. Further, fine-tuning on a stronger model's step-by-step solutions can improve a model even on tasks that it has never solved before \cite{lu2025}. Concerns relating distillation and building RL environments have been raised; for example, Anthropic says that Alibaba used Claude to help build its RL environments \cite{anthropic2026a}. Second, distillation can save compute. DeepSeek called distillation ``both economical and effective'' and found that small models trained with large scale reinforcement learning ``require enormous computational power'' \cite{deepseekai2025}. Third, a stronger model's outputs cost less than data written by experts. A Claude Opus 4.6 or 4.7 response of 10,000 to 25,000 tokens, the length that Nathan Lambert assumed for distillation \cite{lambert2026}, costs about \$0.25 to \$0.63 at Anthropic's price of \$25 per million output tokens \cite{anthropic2026d}. OpenAI reportedly pays experts \$150 an hour to produce training data, in comparison \cite{bloomberg2025}.

On 19 October 2026, the Institute for Progress (IFP) estimated that without distillation, Chinese models would lag the US frontier by about 13 months instead of the current 6.5 months measured from Epoch's ECI scores \cite{fist2026}. Given 13 months represents a two-fold counterfactual lag increase from 6.5 months, IFP's estimates match the reading that distillation represents the ``critical core'' of Chinese AI model development (Section~\ref{sec:9}) and Chhabra's July 2026 remark (Section~\ref{sec:1}). IFP also converts the DeepSeek-R1 experiment described above into ECI points and finds that distillation closed about half of the gap between the student and teacher models \cite{fist2026}. IFP says that its DeepSeek-R1 check ``should not be taken as a robust validation,'' and provides no confidence interval for the lead or for the share of the lead that distillation recovers.

Related work covers frontier AI safety laws and their application to Chinese developers \cite{chen2026a,kodama2026} and Chinese developers' safety policies \cite{zhang2026}. Related work also covers compute efficiency \cite{pilz2023} and Epoch AI's measurements of how far Chinese and open-weight models trail the US frontier and its closed models \cite{edwards2026,emberson2023}.

\section{The accusations and ByteDance's record}\label{sec:3}

\subsection{The accusations}\label{sec:3.1}

The 15 accusations and policy documents made between February and September 2026 are listed in Appendix~\ref{app:A} (Table~\ref{tab:3}). Appendix~\ref{app:A} also describes the 21 accuser and government documents we searched in an attempt to find any mention of ByteDance. Anthropic's September 2026 report gives a separate exchange count for five of the seven developers it accuses, but the counts cover different time windows, and the report does not add the counts into totals \cite{anthropic2026a}. The counts therefore cannot be compared directly or combined. The report's one statement about the size of distillation's benefit is that Anthropic's own research ``found that distillation can deliver significant uplift . . . using fewer exchanges than those harvested'' \cite{anthropic2026a}. That uplift is not quantified; the report gives no numbers to illustrate the extent of uplift. The experiment Anthropic published in October 2026 compares training on full and summarized reasoning transcripts (Section~\ref{sec:2}), and gives no score for the same model trained without the transcripts, so it does not measure the uplift either \cite{anthropic2026e}. The September 2026 NSA, CISA, and FBI advisory identified models including Moonshot's Kimi K3 and DeepSeek's R1 to be built with distilled data, with Kimi K3 from ``Claude Fable 5 data'' \cite{national2026}. The advisory publishes neither evidence nor a measured effect, including no estimate of the development cost saved in using distilled data, although it says that DeepSeek distilled ``to reduce their compute and research costs'' \cite{national2026}, and Section~\ref{sec:2} describes how distillation can lower such costs.

On 21 July 2026, the day before White House Office of Science and Technology Policy (OSTP) Director Michael Kratsios's X post accusing Moonshot of stealing proprietary US technology, Moonshot's head of enterprise business credited Kimi K3's gains to Moonshot's own architecture and a new optimizer, in remarks that National Business Daily presented as Moonshot's response to doubts about K3's originality, including speculation that K3 was distilled \cite{li2026}. Separately, in 2025, DeepSeek's researchers stated during peer review of their R1 paper in Nature that R1 ``did not learn by copying reasoning examples that were generated by OpenAI models'' \cite{gibney2025}. In response to the accusations from the NSA, CISA and FBI advisory, China's commerce ministry said the stated accusations had \zh{于事无凭，于法无据} (``no basis in fact and no basis in law'') \cite{ministry2026}. As of 1 November 2026, we found no US sanctions or US Commerce Department Entity List designations against any of the eight accused developers in response to the 2026 distillation accusations. Two of the eight were already on the Entity List for other reasons, SenseTime since October 2019 and Z.ai (Zhipu) since January 2025 \cite{bureau2019,bureau2025}.

\subsection{ByteDance's rule against distillation}\label{sec:3.2}

According to internal documents reviewed by The Verge, ByteDance had relied on OpenAI's API ``during nearly every phase of development'' of an early model in 2023, including training, mostly through Microsoft's Azure cloud service \cite{heath2023}. ByteDance said that in April 2023, its model team had barred GPT-generated data from its training datasets \cite{he2023,hu2023}, though in December 2023, The Verge reported ByteDance was still using OpenAI's API to evaluate the model \cite{heath2023}. OpenAI called the usage ``minimal'' and said it had suspended ByteDance's account while it investigated \cite{he2023,heath2023}. On the 22 January 2025 release page for Doubao-1.5-pro --- its newest model at the time --- ByteDance maintained that the model's post-training ``\zh{不使用任何其他模型的数据}'' (``does not use any data from other models'') \cite{team2025}. Post-training covers both fine-tuning and reinforcement learning. No later flagship model repeats this statement, and it may apply to Doubao-1.5-pro only (Appendix~\ref{app:B}, Table~\ref{tab:5}). A later model that did use another model's data is ByteDance's 2025 Seed-Coder. According to its 2025 technical report, ByteDance trained Seed-Coder-8B Reasoning --- a reasoning variant of its Seed-Coder coding model --- partly on thousands of solutions to programming problems ``gathered'' from open-weight DeepSeek-R1, followed by reinforcement learning \cite{seed2025}. ByteDance's UI-TARS-2 report used OpenAI's proprietary GPT-4o as a judge during reinforcement learning \cite{wang2025}. Neither use case clearly broke the April 2023 rule, which covered only GPT-generated training data; Seed-Coder's reasoning model learned from DeepSeek-R1's outputs, and UI-TARS-2 used GPT-4o as a scorer and not as a source of training text. Whether ByteDance, however, broke its broader internal rule against distillation remains unknown given it's unclear how binding the rule is.

On 5 August 2026, The Information reported that founder Zhang Yiming had told employees at a meeting in July 2026, after Moonshot released Kimi K3 on 16 July, that ByteDance ``won't resort to distillation as a shortcut'' even if that means temporarily lagging behind its Chinese competitors \cite{luo2026a,osawa2026}. The Chinese technology outlet Guixingren, citing ByteDance insiders, reported that founder Zhang Yiming had said \zh{我们可以接受暂时的落后，但不要蒸馏} (``We can accept temporarily falling behind, but don't distill'') \cite{luo2026a}. According to Guixingren, Zhang said that neither closed models nor open-weight models may be distilled \cite{luo2026a}. At ByteDance's all-staff meeting on 6 August 2026, CEO Liang Rubo said that leading overseas models had widened their lead over ByteDance's language models in the first half of 2026, according to Beijing News \cite{luo2026}. Zhang's reported acceptance of ``temporarily falling behind'' suggests that ByteDance's leaders expected the act of not distilling to cost the company some capability bump, counterfactually.

ByteDance's absence from the 2026 accusations is weak evidence that ByteDance did not distill. ByteDance has had licensed access to OpenAI's models through Microsoft \cite{bakerwhite2024,ford2026}. The international version of ByteDance's coding app Trae served Claude until November 2025, two months after Anthropic stopped selling to companies more than 50\% owned by firms headquartered in China \cite{anthropic2025,south2025a}. ByteDance first launched Trae for users outside China in January 2025, with 1.6 million monthly active users reported across its versions in nearly 200 countries in December 2025 \cite{south2025,trae2025}. Given the accusers identified distillation campaigns by detecting fraudulent accounts and their proxy networks, ByteDance's outputs obtained through its licensed access to OpenAI's models would not appear as fraudulent-account activity and may not be flagged. Under Anthropic's September 2025 restriction, ByteDance had no licensed access to the Claude models that the 2026 accusations name as teachers \cite{anthropic2025}. Anthropic released Claude Opus 4.6, Claude Opus 4.7 and Claude Fable 5 on 5 February, 16 April and 9 June 2026, after Trae stopped serving Claude \cite{anthropic2026,south2025a}. Anthropic says that Alibaba trained Qwen 3.5 to 3.7 on outputs from Claude Opus 4.6 and 4.7, and the joint advisory says that Moonshot built Kimi K3 from ``Claude Fable 5 data'' \cite{anthropic2026a,national2026}. To collect outputs from these three models directly, ByteDance would have needed fraudulent accounts or proxy networks of the kind that the accusers say they detected \cite{anthropic2026a,anthropic2026b}.

\subsection{Other differences between ByteDance and the accused developers}\label{sec:3.3}

This section examines ByteDance's non-distillation advantages (e.g. training-compute advantage), which, if ByteDance did not distill, may explain why ByteDance trails the US frontier on estimated ECI scores by about as much as the accused developers trail it on Epoch's ECI scores.

ByteDance's compute, user base, staff turnover, and product focus differ from the accused developers'. Each of these differences may materially change ByteDance's lag behind the US frontier whether or not ByteDance or its Chinese counterparts distilled.

To contextually quantify ByteDance's non-distillation advantage, we set the phrase ``the critical core,'' as coined by the NSA, CISA, and FBI advisory, to mean that distillation is worth about seven months, roughly equivalent to the accused developers' current lag behind the US frontier (Section~\ref{sec:9}). Our bound (Section~\ref{sec:5.3}) is consistent with this seven-month reading of ``the critical core'' only if ByteDance's non-distillation advantages, which Section~\ref{sec:5} calls c − o, shortened ByteDance's lag by at least about 4.0 months (3.4 months under the US-only correction). Table~\ref{tab:6} compares ByteDance's training compute, for example, with five accused developers that have ECI scores.

ByteDance is estimated to have ordered about 230,000 Nvidia Hopper GPUs in 2024, including H20 chips \cite{williams2024}; DeepSeek's and Moonshot's reported Nvidia GPU figures (about 50,000 and 20,000 Hopper GPUs, respectively) are smaller than ByteDance's \cite{hawkins2026,patel2025}, though the counts in Table~\ref{tab:6} mix chip types, including the H20, which has less than 15\% of an H100's computing power \cite{technode2024} but slightly more memory (96 compared to 80 gigabytes) and higher memory bandwidth (4.0 compared to 3.35 terabytes per second) \cite{nvidia2026a,zhong2025}, and no figures show the compute used to train any one model. On the timeline of export controls, ByteDance placed its 2024 orders for H20s when it needed no US export license \cite{nvidia2025}. Thereafter, the US government required a license for H20 exports to China in April 2025 \cite{nvidia2025}, granted some licenses by August 2025 \cite{nvidia2026} and moved license applications for the stronger H200 to case-by-case review in January 2026 \cite{bureau2026}. The Institute for Progress estimates that Chinese entities could access computing capacity abroad equal to about 1.05 million Nvidia H100 chips by the end of 2026 \cite{fist2026}. The Institute for Progress attributes about a quarter of the overseas capacity available to Chinese entities to identifiable rentals from Western cloud providers and newer GPU-rental companies \cite{fist2026}. By the Institute for Progress's account, ByteDance uses the vast majority of the identifiable rented capacity abroad that serves Chinese entities \cite{fist2026}. The Institute for Progress's compute estimates do not show how much rented capacity trained Seed 2.0 Pro or Seed 2.1 Pro. Chips used to serve users are counted, so disclosed training runs are a closer metric for estimating compute behind one model. ByteDance's largest disclosed training run whose compute we could estimate is an undated three-month pretraining job on 9,600 Hopper GPUs for an unnamed dense production model of more than 70 billion parameters, described in a paper first posted in September 2025 \cite{wan2025}. That job used about four to six times as many GPUs as the largest disclosed runs of DeepSeek \cite{deepseekai2024}, MiniMax \cite{minimax2025} and Alibaba \cite{qian2024}, all of which date from 2025 or earlier. At 30 to 40\% utilization of H100-class chips, and counting the 97\% of the three months in which ByteDance reports the job was training, the job used about 2.2 to 2.9 × 10²⁵ FLOP \cite{wan2025}. That is 3.2 to 4.3 times GLM-5's 6.8 × 10²⁴ FLOP, the median of Epoch's training-compute estimates for the accused developers' 2026 models in Table~\ref{tab:6} \cite{epoch2026b}. Using Section~\ref{sec:5.5}'s conversion, we roughly estimate a 3.2 to 4.3-fold compute advantage is worth about 2.8 to 3.5 months of progress at the US frontier on aggregated 2024--2026 data, and about 1.8 to 2.2 months on 2025--2026 data. On our slope of 10.9 ECI points per tenfold for Chinese models alone (Appendix~\ref{app:E}), a 3.2 to 4.3-fold compute advantage is worth about 4.1 to 5.1 months.

ByteDance's Doubao public-relations head said on 19 October 2026 that about 10\% of the company's compute goes to video-generation models, but no source gives the share for language models \cite{wang2026}.

Because ByteDance has not disclosed the compute used to train Seed 2.0 Pro or Seed 2.1 Pro, we cannot substantiate ByteDance's non-distillation advantages as an explanation for why ByteDance trailed the US frontier on estimated ECI by as much as the accused developers did on actual ECI, nor can we use the public record to rule out that ByteDance did in fact distill for its two flagship models. We found no parameter count or training-token count for Seed 2.0 Pro or Seed 2.1 Pro in ByteDance's model cards \cite{seed2026,seed2026a}, so we also cannot estimate their training compute from model size. A parameter count alone would not be enough, because developers now train models on many more tokens per parameter than the compute-optimal ratio of about 20 tokens per parameter \cite{hoffmann2022}. ByteDance trained its open-weight Seed-OSS-36B model, for example, on 12 trillion tokens, or about 330 tokens per parameter \cite{seed2025a}.

Sections~\ref{sec:5.5} and \ref{sec:6.3} nonetheless convert ByteDance's chip orders and its disclosed training run into months of US progress, with the caveat that neither is the training compute of either flagship model.

\section{Measuring ByteDance's lag behind the US frontier}\label{sec:4}

\subsection{Data and definitions}\label{sec:4.1}

Epoch AI estimates its Capabilities Index (ECI) by finding the capability scores that best explain how 271 models performed on 57 benchmarks \cite{epoch2026a,ho2025}. The ECI comes from an item-response model in which a model's expected score on a benchmark, rescaled between chance and the maximum, is σ(α\textsubscript{b}(ECI\textsubscript{m} − EDI\textsubscript{b})) --- a value that depends on how far the model's capability exceeds the benchmark's difficulty. Here \(\sigma\) is the logistic function, \({\mathrm{ECI}}_{m}\) is model \(m\)'s capability score, \({\mathrm{EDI}}_{b}\) is benchmark \(b\)'s difficulty and \(\alpha_{b}\) is benchmark \(b\)'s slope. Epoch scales the ECI so that Claude 3.5 Sonnet scores 130 and GPT-5 scores 150. We also reproduced Epoch's published ECI scores from Epoch's released data (downloaded 9 October 2026) and the differences came within 0.01 points. Epoch has scored models from five of the eight accused developers (Alibaba, DeepSeek, MiniMax, Moonshot and Z.ai); no ByteDance flagship models were scored, however. We cannot repeat our comparison for cyber capabilities alone, because ByteDance's tables include only one cybersecurity benchmark, CyberGym, for Seed 2.1 Pro and none for Seed 2.0 Pro, and no independent evaluator has published cyber scores for either model (Section~\ref{sec:4.5}). Section~\ref{sec:9} compares the lag of one accused developer's model, Z.ai's GLM-5.3, on the US Center for AI Standards and Innovation's (CAISI) cyber benchmarks with its lag on the ECI.

We define the US frontier on a given date as the highest ECI score among US models released by that date. The US frontier rose by 1.35 ECI points per month on average over 2024--2026 (95\% CI 1.29--1.40, or 1.19--1.71 including uncertainty in Epoch's ECI scores). We estimate the 1.35 points per month by regressing the ECI scores of record-setting US models on their release dates, with a bootstrap over the record-setting models for the first interval. The Institute for Progress puts the US frontier's rise at a similar 15.7 ECI points per year, or about 1.31 points per month \cite{fist2026}. The Institute for Progress also measures the US lead on the ECI, citing the ECI's coverage of many tasks and its resistance to saturation and contamination \cite{fist2026}. We measure a Chinese model's lag behind the US frontier in two ways. The lag in months of US progress is the number of ECI points by which the model falls short of the US frontier on its release date, divided by 1.35 points per month. The lag at release is the time between the model's release and the date on which a US model first reached the model's ECI score. The lag at release jumps by months whenever a small change in a model's score moves it past a US model's score. We therefore base inference on the lag in months of US progress, and ``lag'' means this measure unless we say otherwise. We call a model that set a new high ECI score for its developer when it was released a new-best model. We then compare ByteDance's flagship models with the accused developers' new-best models.

Except for the calibration in Section~\ref{sec:4.2}, which uses Epoch's scores of 9 October 2026, all ECI scores in this paper come from the data that Epoch published on 1 November 2026. To note, however, Epoch has since refitted the index in early November 2026, so the scores in the files that Epoch publishes now differ slightly from the scores in this paper. DeepSeek released two new-best models, V4-Flash and V4-Pro, on the same day (24 April 2026); for this paper, we only use V4-Pro, which is the stronger of the two. If we had counted both V4-Flash and V4-Pro, the average lag difference in Section~\ref{sec:4.3} would change from −0.3 to −0.6 months.

\subsection{Estimating ECI scores from model-card tables}\label{sec:4.2}

Because Epoch has not scored ByteDance's flagship models, we used ByteDance's benchmark tables from the model cards to estimate their ECI scores. These tables compare each ByteDance model with three or four US models that Epoch has scored. For each benchmark row in a developer's table, we fix each comparison model's capability at its Epoch ECI score. We also fix the row's slope, the rate at which expected score rises with capability, at Epoch's median benchmark slope (α = 0.114 per ECI point). We then estimate the row's difficulty from the comparison models' scores. Finally, we estimate the developer's own model's ECI score from its scores on all rows, by least squares on the logit scale:

\begin{equation}
\begin{gathered}
{\widehat{\mathrm{EDI}}}_{b} = \frac{1}{\left| A_{b} \right|}\sum_{a \in A_{b}}\left( {\mathrm{ECI}}_{a} - \frac{1}{\alpha}\operatorname{logit} s_{ab} \right),\\
{\widehat{\mathrm{ECI}}}_{t} = \frac{1}{B}\sum_{b}\left( {\widehat{\mathrm{EDI}}}_{b} + \frac{1}{\alpha}\operatorname{logit} s_{tb} \right),
\end{gathered}
\label{eq:1}
\end{equation}

where \(s_{ab}\) is comparison model \(a\)'s rescaled score on row \(b\), \(A_{b}\) is the set of comparison models on row \(b\), \(s_{tb}\) is the developer's own model's rescaled score and \(B\) is the number of rows. We bootstrap over the benchmark rows of each table and over the comparison models' ECI scores to get uncertainty intervals (Appendix~\ref{app:C}, Table~\ref{tab:7}). Each score enters as the reported percentage divided by 100. If we had rescaled ByteDance's rows from standard multiple-choice benchmarks, such as GPQA Diamond, to correct for chance or random guessing, our estimate for either ByteDance model would not change by more than 0.01 points.

Developers may present their own models favorably in their own tables. To measure this, we applied the estimator of equation~\eqref{eq:1} to the Hugging Face model cards of 14 Chinese flagship models that Epoch has also scored, from five accused developers, and compared the table-derived scores with Epoch's (Figure~\ref{fig:6}). We call these 14 models the calibration models. For all 14 calibration models, the ECI score that this estimator reads from the developer's own table is higher than Epoch's published score. The overstatement averages 4.04 points (SD 1.41; \(t\)-test p = 7.8 × 10\textsuperscript{−8}), about three months of progress at the US frontier.

About 0.6 points of the 4.04-point overstatement is an artifact of this estimator. Because the estimator fixes one slope for every benchmark, it pulls each model's estimate toward the average of the models in the same table, and developers' own models sit about two ECI points below that average (Appendix~\ref{app:C}, Table~\ref{tab:7}). After an adjustment for this pull, developers' own models are still overstated by 3.4 ECI points on average (SD 1.2). The developer's own model is the most overestimated model in its own table in 15 of the 20 calibration tables (the 14 flagship tables and six for smaller or variant models) after the adjustment and in 17 before it (Table~\ref{tab:7}), against 3.6 expected if developers' models were overstated no more than their comparison models (exact p = 2.8 × 10\textsuperscript{−8}).

A 4-point overstatement does not automatically mean a score is misreported; a developer that reports every benchmark score accurately can still produce an inflated ECI estimate by selectively choosing benchmarks on which its own model does well, or by tuning its own model while running rival models at default API settings. The extent of overstatement of ECI scores appears to be similar across the five Chinese developers, and a Kruskal-Wallis test shows no detectable difference that any one developer inflates its scores more than another (p=0.63). To test whether overstatement is specific to Chinese developers or a feature broadly exhibited in developers' own tables, we separately checked for overstatement in Nvidia's Nemotron 3 Ultra model --- a US-developed model --- as a basis of comparison and found that its published tables overstated its capabilities by 2.5 ECI points (90\% interval 0.8 to 4.4 points, Table~\ref{tab:7}), though whether Chinese developers overstate their own models more or less than US developers do remains unclear.

\subsection{Results for ByteDance}\label{sec:4.3}

ByteDance's two flagship models examined in this paper are Seed 2.0 Pro (released 14 February 2026, marketed as Doubao-Seed-2.0-pro) and Seed 2.1 Pro (released 23 June 2026, marketed as Doubao 2.1 Pro). Seed 2.0 Pro in its model card is compared with four US models on 99 benchmark rows; Seed 2.1 Pro is compared with three on 56 rows \cite{seed2026,seed2026a}.

\begin{figure}[tbp]
\centering
\includegraphics[width=1.000\linewidth]{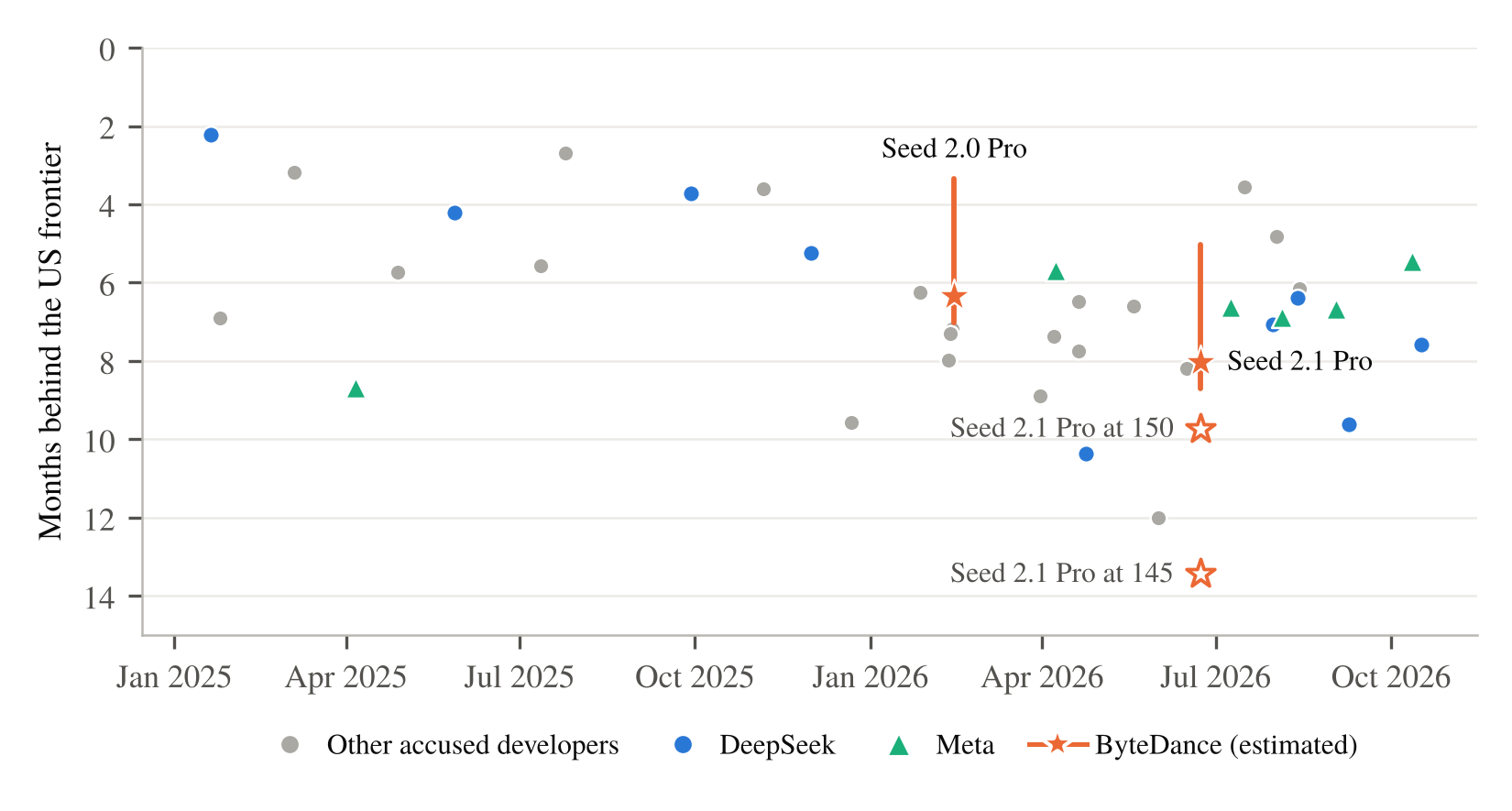}

\caption[]{After correcting for (likely) inflated self-reporting, ByteDance's 2026 flagship models fall within the band of the accused developers' new-best models. Meta's new-best models (green triangles) trailed the US frontier by 5.5 to 8.7 months in 2025 and 2026, about as far as the accused developers' new-best models (gray, with DeepSeek in blue). Orange stars mark Seed 2.0 Pro and Seed 2.1 Pro at the 14-model correction, with a line from the uncorrected estimate to the US-only correction. Hollow stars mark the scenarios in which Seed 2.1 Pro's true ECI is 150 or 145. Lag is the number of ECI points by which a model trails the US frontier on its release date, divided by 1.35 points per month. Sources: ByteDance's model cards \cite{seed2026,seed2026a}, Epoch AI's ECI scores \cite{epoch2026a} and our estimates.}\label{fig:2}

\end{figure}

Without correcting for potentially inflated capability scores, ByteDance's model-card tables would place Seed 2.0 Pro at 152.0 ECI points and Seed 2.1 Pro at 156.3 (Table~\ref{tab:1} and Figure~\ref{fig:2}). These scores would place Seed 2.0 Pro and Seed 2.1 Pro about 3.4 and 5.0 months behind the US frontier at time of release, respectively. Before the correction, ByteDance's two models would trail the US frontier by about 3.3 months less, on average, than the accused developers' new-best models released within 60 days of each ByteDance model (Table~\ref{tab:1}). However, after accounting for correction --- calculated by the average overstatement of 14 models in aggregate (Appendix~\ref{app:C}, Table~\ref{tab:7}) --- Seed 2.0 Pro returns 148.0 ECI points (90\% prediction interval 145.3--150.7); Seed 2.1 Pro returns 152.3 points (90\% prediction interval 149.5--155.1). Relatedly, the uncertainty interval around each corrected score is wider than it would be absent correction, given the correction accounts for how much the overstatement varied across the 14 models (SD 1.41 points).

Crucially, we noticed that ByteDance's tables compare its models only with US models; the tables of the 14 calibration models (Section~\ref{sec:4.2}) instead compare each model with both US and Chinese competitors. We then estimated the calibration models' scores using only the US models in their table. We called this the US-only correction, and we found that the US-only correction is 4.95 points, larger than the 14-model correction of 4.04 points. Accounting for the US-only correction, Seed 2.0 Pro returns 147.1 ECI points and Seed 2.1 Pro returns 151.4 ECI points. Both results, US-only correction or aggregate 14-model correction, are reported as we cannot substantiate which fits ByteDance's tables better from the calibration data.

Under the 14-model correction, Seed 2.0 Pro trailed the US frontier by 6.3 months and Seed 2.1 Pro by 8.0 months. The accused developers' new-best models used as reference, meaning those released within 60 days before or after each ByteDance model we examined, trailed the US frontier by 7.8 months (7 models) and 7.2 months (9 models) on average. In October 2026, the Institute for Progress put the lag of the best Chinese models at 6.5 months on Epoch's ECI \cite{fist2026}. On METR's measure of how long a software task a model can complete, the Institute for Progress found a lag of 6.6 months, using Chinese models released up to November 2025 \cite{fist2026}.

Averaged over the two models, the lag difference, ByteDance's lag minus the reference average, is −0.3 months (95\% confidence interval −4.3 to +3.6 months; standard error 2.01 months; Appendix~\ref{app:D}, Table~\ref{tab:8}). A lag difference of −0.3 months means that ByteDance trails the US frontier by 0.3 months less than the accused developers' models do.

\begingroup\footnotesize
\par\addvspace{5pt}

\captionsetup{hypcap=false,skip=3.5pt}\captionof{table}[]{After the correction for developers' overstatement of their own models, ByteDance's 2026 flagship models trail the US frontier by about as much as the accused developers' new-best models from the same months. In this table, ``Raw ECI'' refers to estimates before 4.04 ECI correction, with a 90\% bootstrap interval. Corrected ECI is Raw ECI minus 4.04 points (14-model correction) or 4.95 points (US-only correction), with the correction's spread across the calibration models added to the variance (90\% prediction interval). The reference models for each ByteDance model are the accused developers' new-best models released within 60 days before or after it (we counted 7 for Seed 2.0 Pro and 9 for Seed 2.1 Pro), and the best reference model is the one with the shortest lag (Kimi K2.5 and Kimi K3). We then calculate the difference by subtracting the reference average from ByteDance's lag, in months, relative to US progress. If lag is measured as lag at release instead, the average difference is about −1.2 months.}\label{tab:1}\nopagebreak

Lags are represented in months of US progress at 1.35 ECI points per month. The scenario rows set Seed 2.1 Pro's true ECI at 150 or 145 and lower Seed 2.0 Pro's corrected ECI by the same number of points. Sources: ByteDance's model cards \cite{seed2026,seed2026a}, Epoch AI's ECI scores \cite{epoch2026a} and our estimates.

\renewcommand{\theHtable}{\arabic{table}.body}
\setlength{\LTpre}{5.5pt}

\begin{longtable}[]{@{}
  >{\raggedright\arraybackslash}p{(\columnwidth - 4\tabcolsep) * \real{0.4934}}
  >{\raggedright\arraybackslash}p{(\columnwidth - 4\tabcolsep) * \real{0.2533}}
  >{\raggedright\arraybackslash}p{(\columnwidth - 4\tabcolsep) * \real{0.2533}}@{}}
\toprule\noalign{}
\begin{minipage}[b]{\linewidth}\raggedright
\end{minipage} & \begin{minipage}[b]{\linewidth}\raggedright
\textbf{Seed 2.0 Pro (14 Feb 2026)}
\end{minipage} & \begin{minipage}[b]{\linewidth}\raggedright
\textbf{Seed 2.1 Pro (23 Jun 2026)}
\end{minipage} \\
\midrule\noalign{}
\endhead
\bottomrule\noalign{}
\endlastfoot
Benchmark rows used & 99 & 56 \\
Raw ECI from own table (90\% CI) & 152.0 (150.6 to 153.4) & 156.3 (154.8 to 157.9) \\
Corrected ECI, 14-model correction {[}90\% PI{]} & 148.0 {[}145.3 to 150.7{]} & 152.3 {[}149.5 to 155.1{]} \\
Corrected ECI, US-only correction & 147.1 & 151.4 \\
US frontier on release date & 156.5 (GPT-5.2 Pro) & 163.1 (GPT-5.5 Pro) \\
Lag in months: raw / 14-model / US-only & 3.4 / 6.3 / 7.0 & 5.0 / 8.0 / 8.7 \\
Reference average (\(n\)); best reference model & 7.8 (7); 6.3 (Kimi K2.5) & 7.2 (9); 3.6 (Kimi K3) \\
Difference from reference average: raw / 14-model / US-only & −4.5 / −1.5 / −0.8 & −2.2 / +0.8 / +1.5 \\
Scenario at 150: ECI; lag; difference & 145.7; 8.1; +0.3 & 150.0; 9.7; +2.5 \\
Scenario at 145: ECI; lag; difference & 140.7; 11.8; +4.0 & 145.0; 13.4; +6.2 \\
Average difference, 14-model correction & −0.3 (SE 2.0); 95\% CI −4.3 to +3.6 & \\
Average difference, US-only correction & +0.3; 95\% CI −3.6 to +4.3 & \\
Average difference, uncorrected & −3.3; 95\% CI about −6.6 to 0.0 & \\
Average difference, scenarios at 150 and 145 & +1.4 and +5.1 & \\
\end{longtable}

\addtocounter{table}{-1}
\endgroup

\subsection{Robustness checks}\label{sec:4.4}

Appendix~\ref{app:D} reports four robustness checks, which vary the window length, put each accused developer in ByteDance's place, leave out the two reference models that trail by more than 10 months, and compare ByteDance with the best reference model instead of the average. None of them changes the conclusion that ByteDance's lag is within the range of the accused developers' lags.

\subsection{Other evaluations of ByteDance's models}\label{sec:4.5}

SuperCLUE, a Chinese benchmark organization that runs models itself, ranked ByteDance's Seed 2.0 Pro first among Chinese models in March 2026, behind three US models \cite{superclue2025}. SuperCLUE's questions are in Chinese, and its July 2026 edition weighted agentic programming at 25\%, mathematical reasoning at 18\%, scientific reasoning, precise instruction following and hallucination control at 16\% each, and agentic task planning at 9\% \cite{keji2026a}. As a side note, SuperCLUE's 2023 editions had a section on Chinese idioms and classical Chinese poetry, but its 2026 editions do not have such sections \cite{superclue2023}. SuperCLUE's July 2026 edition ranked Doubao-Seed-2.1-pro third of 12 Chinese models when it was first published on 6 August 2026, behind Alibaba's Qwen3.8-Max and Moonshot's Kimi K3 \cite{keji2026a}. By 9 October 2026, after SuperCLUE had added models released in August and September, the same edition ranked it ninth of 18, behind models from DeepSeek, Alibaba, Zhipu and Moonshot \cite{superclue2025}. The fall from third to ninth reflects the six newer models that SuperCLUE added. SuperCLUE's questions are in Chinese, and its weights and set of models differ from those behind Epoch's index, so its rankings fit Seed 2.1 Pro's estimate both with and without the 4.04-point correction. In SuperCLUE's July 2026 evaluation, Seed 2.1 Pro lagged behind leading Chinese models most in agentic coding: 51.6, against 75.8 for Moonshot's Kimi K3 \cite{superclue2025}; Anthropic says that the campaigns in its February 2026 report targeted Claude's ``agentic reasoning, tool use, and coding'' \cite{anthropic2026b}. Our data cannot solely substantiate whether the accused developers' lead in agentic coding comes from distillation or from differences in what ByteDance and the accused developers chose to train for. Artificial Analysis \cite{analysis2026}, the US Center for AI Standards and Innovation (CAISI) \cite{center2026,center2026a}, the UK AI Security Institute \cite{uk2026,uk2026a} and METR have published no score for Seed 2.0 Pro or Seed 2.1 Pro.

Arena's web-development leaderboard of 11 September 2026 ranks the Seed 2.1 Pro preview 38th; Qwen3.8 Max 0902, Kimi K3, GLM-5.3 and DeepSeek V4.1 Flash were ranked 4th to 16th and all were released three weeks to two and a half months after Seed 2.1 Pro \cite{arena2026}. The Chinese evaluation community \zh{晓天衡宇} further measured 58.41 on Terminal-Bench for Seed 2.1 Pro in July 2026, as opposed to the 71.0 that ByteDance had previously reported on Terminal-Bench 2.1; the harness or benchmark version is not disclosed by \zh{晓天衡宇}, however \cite{seed2026a,skylenage2026}.

\subsection{Lower estimates of Seed 2.1 Pro's ECI score}\label{sec:4.6}

The corrected estimate of 152.3 as Seed 2.1 Pro's true ECI anchors on the assumption that ByteDance's table overstated its capabilities by as much as the average overstatement of 14 calibration models of 4.04 ECI points. Two third-party coding evaluations are consistent with ByteDance's performance on select benchmarks being overstated in its table (Section~\ref{sec:4.5}); we also found that a second way of estimating ECI score from the table also gives lower figures than ByteDance would suggest.

\begin{figure}[tbp]
\centering
\includegraphics[width=1.000\linewidth]{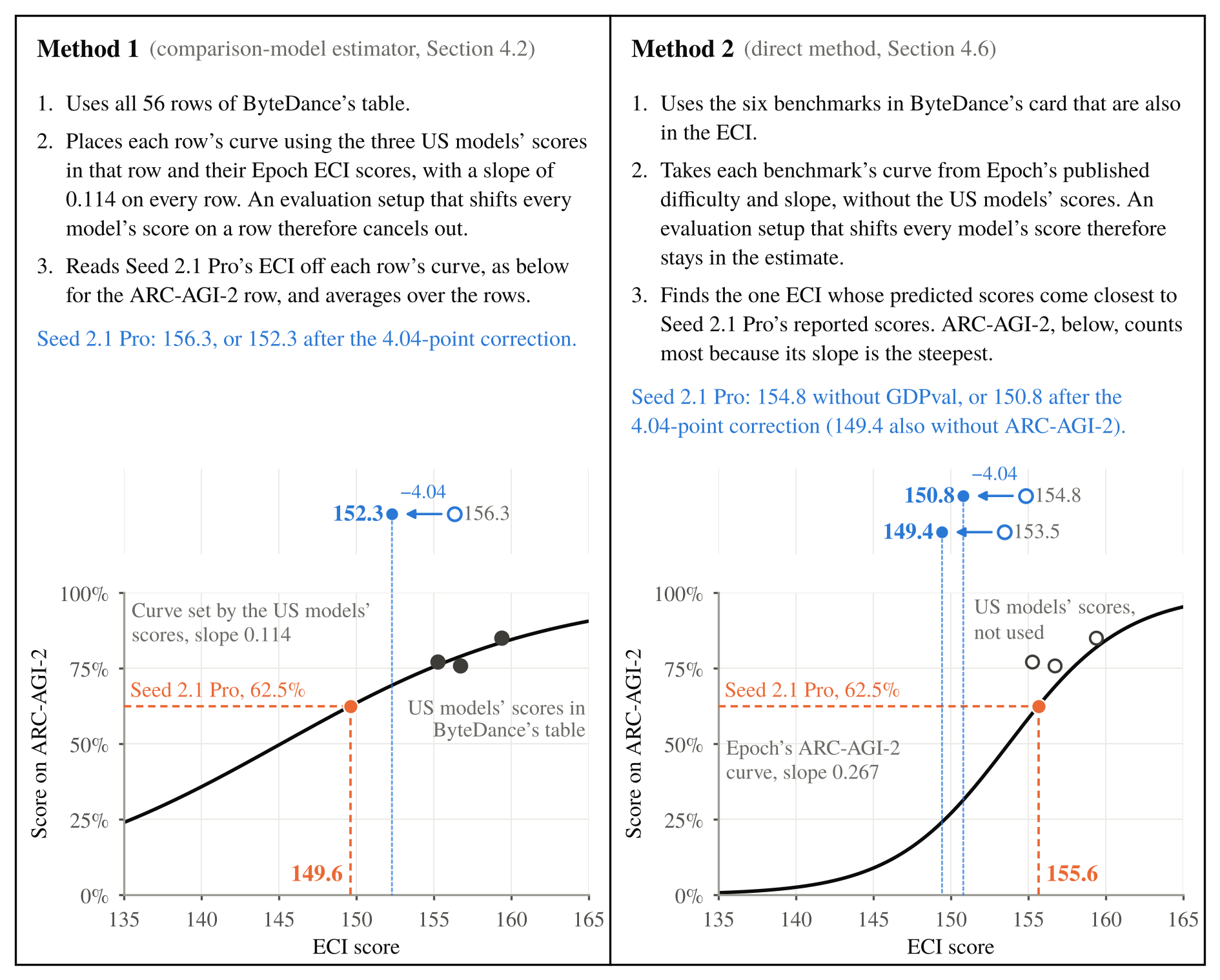}

\caption[]{How Method 1 and Method 2 estimate Seed 2.1 Pro's ECI score, with the ARC-AGI-2 benchmark as the example. Sources: \cite{seed2026a,epoch2026a} and our estimates.}\label{fig:3}

\end{figure}

The corrected estimate of 152.3 comes from the comparison-model estimator of Section~\ref{sec:4.2}, the method we use throughout the paper, which we will call Method 1. Method 1 uses all 56 rows of ByteDance's table, and calculates each row's difficulty from the scores of three US models whose ECI scores have been measured by Epoch. Method 2, which we call the direct method, however, ignores the US models' scores and uses only the six benchmarks in ByteDance's model card that are also in the ECI. These six benchmarks which we isolate are ARC-AGI-2, Terminal-Bench, OSWorld, GDPval, APEX-Agents and PostTrainBench \cite{seed2026a,epoch2026a}. Method 2 takes Epoch's published difficulty and slope for each of the six benchmarks, where we then find the predicted ECI score that best matches the scores that ByteDance reports. In other words, Method 2 directly converts ByteDance's reported scores into an ECI with Epoch's parameters, unlike Method 1 (Figure~\ref{fig:3}). Method 2 therefore does not depend on how ByteDance scored the three US models. For example, this would matter if ByteDance tested its competitors under worse conditions than its own model, as the US models' scores in its table would be too low, and Method 1, which measures Seed 2.1 Pro against those scores, would then overstate Seed 2.1 Pro's ECI.

Method 2 relies heavily on ARC-AGI-2, a benchmark of abstract reasoning puzzles, on which ByteDance reports Seed 2.1 Pro scored 62.5\%, though unverified. When Method 2 is applied to ByteDance's reported numbers, we calculated a score of 155 ECI before correction when GDPval is left out, 151 after accounting for the usual 4.04-point correction for overstatement, and below 150 if ARC-AGI-2 is also left out. There are also two further assumptions that can bring the ECI score down to about 145. We take each of these figures seriously, and the 150 and 145 ECI figures are referenced throughout the paper as plausible ECI scores to consider.

\begin{figure}[tbp]
\centering
\includegraphics[width=1.000\linewidth]{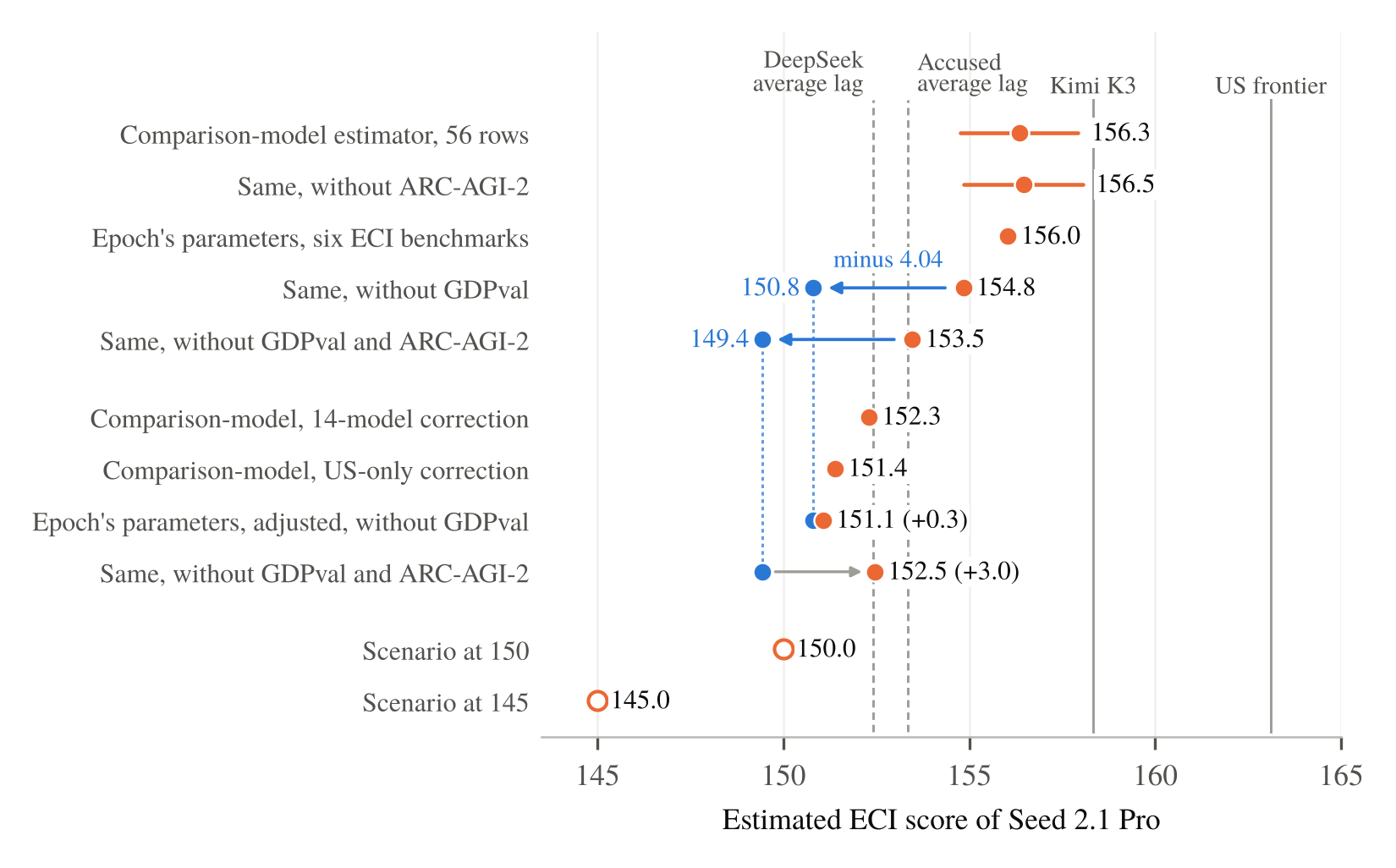}

\caption[]{Seed 2.1 Pro's estimated ECI under each method, before and after correction. Rows labeled ``Comparison-model'' use Method 1, and rows labeled ``Epoch's parameters'' use Method 2 (Section~\ref{sec:4.6}). Lines on the first two rows are 90\% bootstrap intervals. Without correction, the estimated ECI of Seed 2.1 Pro is greater than the ECI that a model released on 23 June 2026 would need to match the accused developers' average lag (153.4) or DeepSeek's (152.4). The corrected estimates sit near or below those lines, and the scenarios at 150 and 145 sit below them. Blue arrows subtract the 4.04-point correction from Method 2's estimates without GDPval and without GDPval and ARC-AGI-2, which gives 150.8 and 149.4. Sources: \cite{seed2026a,epoch2026a} and our estimates.}\label{fig:4}

\end{figure}

ARC-AGI-2 carries the most weight in Method 2 because its slope is the steepest of the six benchmarks, and on its own it implies 155.6. Method 2 gives 156.0 on all six benchmarks, 154.8 without GDPval, whose metric in ByteDance's card probably differs from Epoch's, and 153.5 without GDPval and ARC-AGI-2 (Figure~\ref{fig:4}). On APEX-Agents, Method 2 gives 148.2 for Seed 2.1 Pro but also 148.1 to 149.1 for GPT-5.5, Claude Opus 4.7 and Gemini 3.1 Pro, which Epoch scores at 155.2 to 159.4, so that benchmark reflects ByteDance's evaluation setup more than Seed 2.1 Pro's capability. Under Method 1, the inclusion of ARC-AGI-2 in the calculus would lower the ECI estimate given Seed 2.1 Pro's 62.5\% is well below the three US models' (i.e. 85.0\% for GPT-5.5, 75.8\% for Claude Opus 4.7, and 77.1\% for Gemini 3.1 Pro). Removing ARC-AGI-2 from the 56 rows used in Method 1 (ARC-AGI-2's row implies an ECI of 149.6), the ECI estimation of Seed 2.1 Pro shifts from 156.3 to 156.5. This is to say, Method 1 does not rely on ARC-AGI-2 in calculating for estimated ECI.

As a check, we also applied Method 2 to the three US models' scores in ByteDance's table, given Epoch has already measured their true ECI scores. In theory, if Method 2 worked perfectly on ByteDance's table, we should expect the conversion of the three US models' benchmark scores on that table to return back their true, Epoch ECI score (159.4 for GPT-5.5, 156.7 for Claude Opus 4.7, and 155.2 for Gemini 3.1 Pro). Instead, it returned scores that were on average 0.8 points too high with all six benchmarks, 0.3 points too low without GDPval, and 3.0 points too low without GDPval and ARC-AGI-2. If ByteDance tested Seed 2.1 Pro the same way it tested the US models, Method 2's estimates for Seed 2.1 Pro should in theory be off by the same amounts. Thus, adjusting Seed 2.1 Pro's Method 2 estimates by those amounts (see Figure~\ref{fig:4}) and then subtracting the 4.04-point correction gives an ECI score of 151.1 to 152.5, which is relatively close to Method 1's 152.3 (Figure~\ref{fig:4}). Without the adjustment, subtracting the 4.04-point correction from Method 2's estimates gives 150.8 without GDPval and 149.4 without GDPval and ARC-AGI-2. The path to ECI of 145 starts from Method 2 without GDPval and ARC-AGI-2 and assumes ByteDance tested the three US models less favorably than Seed 2.1 Pro (i.e. ByteDance overstates on average by 3.0 points against the three US models' scores in its tables). If ByteDance had tested all four models the same way, however, adding the 3.0 points back before the Terminal-Bench and largest-overstatement steps gives an ECI of about 148.

We foresee the possibility that Seed 2.1 Pro's true ECI can be even lower, calculated at about 145 from taking two further assumptions. First, we use the measured 58.41 on Terminal-Bench instead of ByteDance's reported 71.0 (Section~\ref{sec:4.5}) which lowers 149.4 to 147.8 under Method 2 (without GDPval and ARC-AGI-2). Second, further subtracting the largest overstatement across the 14 calibration models (i.e. 6.67 points for Z.ai's GLM-4.7), instead of the average 4.04-point overstatement, lowers Seed 2.1 Pro's estimated ECI to 145.1. The same largest overstatement applied to Method 1 gives 149.7.

A true score of 150 would mean that ByteDance's table overstated Seed 2.1 Pro by 6.3 points --- which is within the range of the 14 calibration models. Though a true score of 145 would mean an overstatement of 11.3 points which is more than any calibration model's overstatement, that does not rule out 145 as Seed 2.1 Pro's true ECI. 145 may be possible given the combination of unverified scores (e.g. ARC-AGI-2), contradicted scores (e.g. Terminal-Bench), an evaluation setup that may have scored the US models lower than Seed 2.1 Pro, and the third-party coding evaluations in Section~\ref{sec:4.5} that are relevant circumstantially. ByteDance's table alone cannot tell whether Seed 2.1 Pro's true score is near 152 or near 145.

\section{What the lag difference measures}\label{sec:5}

\subsection{Distillation, ByteDance's other advantages and organizational weakness}\label{sec:5.1}

To operationalize how much of the lag difference between ByteDance and the accused developers comes from distillation, from ByteDance's other advantages and from organizational weakness, we roughly propose a simple mathematical expression. Let δ be the number of months by which distillation shortened the accused developers' lag behind the US frontier. Let c be the number of months by which ByteDance's other advantages, in compute, users and staff, shortened ByteDance's lag. Let o be the number of months by which organizational weakness at ByteDance, relative to the accused developers, lengthened ByteDance's lag. Organizational weakness means anything other than distillation that counterfactually lowers the optimal capability gains, measured in ECI, of a developer, given its available resources (i.e. compute and staff). A positive c means that ByteDance would lead the accused developers if neither side distilled and both used their given resources as well as the other, and a negative o means that ByteDance's team is more effective than the accused developers'.

We roughly put organizational weakness into two buckets:

\begin{enumerate}
\def\labelenumi{(\arabic{enumi})}
\item
  Execution weakness, such as poorly led teams, abandoned training runs or slow adoption of better methods, such that capability is lowered across skills.
\item
  Poor product focus --- a choice to train for skills that do not meaningfully increase capabilities, as measured by ECI (e.g. greater training focus on consumer chats instead of agentic coding).
\end{enumerate}

If ByteDance did not distill (which we think is likely), the lag difference d equals distillation's benefit minus ByteDance's other advantages, plus organizational weakness, plus ε, the variation in lag from one release to the next and the error in estimating ByteDance's scores:

\begin{equation}
d = \delta - c + o + \varepsilon.
\label{eq:2}
\end{equation}

Rearranged, δ + o = d + c − ε. The right side, d + c, represents the number of months by which ByteDance trails where it theoretically should be given its available resources (e.g. compute, users, and staff). Accounting for noise (ε), ByteDance's lag can be attributed to distillation's benefit to the accused developers (δ) and internal organizational weakness at ByteDance (o). The lag comparison measures only the total, so to what extent some number of months of lag can be attributed to δ and o is unclear. Section~\ref{sec:7} therefore estimates distillation's benefit separately.

We thus estimate the two, c and δ, separately from other evidence. For c, we convert ByteDance's extra compute into months of US progress (Sections~\ref{sec:5.5} and \ref{sec:6.3}). For δ, we measure whether the accused developers' models are more capable than their training compute predicts, as distilled models should in theory be (Section~\ref{sec:7.1}). Subtracting δ from d + c, the months by which ByteDance trails the capability its resources should give it counterfactually, leaves organizational weakness o (Section~\ref{sec:7.2}).

A lag difference of about zero would mean the benefits of distillation, plus any organizational weakness at ByteDance, match ByteDance's other, non-distillation advantages (i.e. compute, users and staff). If distillation provides zero benefit --- meaning if the accused developers did not distill or if they did, they gained nothing from distillation, which we think is highly unlikely (Section~\ref{sec:2}) --- and if ByteDance had no other advantages over the accused developers and no organizational weakness, we would also see a lag difference of zero in theory. Why ByteDance abstains from distillation affects how large c is likely to be; for example, if ByteDance abstains from distillation because its compute and staff let it keep up without distilling, c is likely to be substantially larger relative to if ByteDance abstains from distillation because of reasons unrelated to resources, such as US government scrutiny over TikTok (Appendix~\ref{app:B}). Our δ counts only how far behind the US frontier each new-best model is on the day it is released and it does not count any effect on how often developers release new-best models. This means if distillation also uplifts the accused developers to release new-best models more often, δ does not account for this such that δ likely understates distillation's total effect.

Interpreting lag difference as evidence of distillation's benefit hinges on five assumptions:

\begin{enumerate}
\def\labelenumi{\arabic{enumi}.}
\item
  ByteDance did not train Seed 2.0 Pro and Seed 2.1 Pro on other companies' model output whether those outputs are from closed or open-weight models and regardless if distillation was authorized.
\item
  ByteDance's model-card tables overstate ByteDance's model capabilities by about 4 ECI points that we measured on average from the tables of 14 calibration models.
\item
  A 60-day window within release of Seed 2.0 Pro and Seed 2.1 Pro is an appropriate period for choosing which of the accused developers' new-best models to compare with when measuring average lag.
\item
  Given lag difference is represented by δ − c + o (+ \(\varepsilon\)), we assume c and o are the same for both of ByteDance's releases and are independent from how much distillation helped the accused developers.
\item
  Apart from its other advantages and its organizational weakness, ByteDance differs from a typical accused developer by no more than the accused developers differ from one another, and its lag behind the US frontier varies from one release to the next by as much as theirs does.
\end{enumerate}

We are least confident in the first assumption; we cannot substantiate, from the publicly available evidence, that ByteDance did not distill in the training process of Seed 2.0 Pro and Seed 2.1 Pro with a level of certainty enough to rule out that some form of distillation occurred. ByteDance's 2025 Seed-Coder model was trained on DeepSeek-R1 outputs. ByteDance's compliance with its rules against distillation has also not been audited; Seed 2.0 Pro and Seed 2.1 Pro were also released before the July 2026 meeting at which, according to press reports, ByteDance's founder, Zhang Yiming, said that the rule covers open-weight models. If ByteDance did distill, this paper's comparison measures the difference in lag between two groups that both distilled. Our upper bound would then understate distillation's benefit to the accused developers.

Suppose ByteDance trained on outputs from Chinese open-weight models, like DeepSeek-R1, but not on outputs from US models, as it did in part with Seed-Coder in 2025. In this case, the mathematical expression would then quantify to what extent the accused developers gained more from distilling US models than ByteDance gained from distilling Chinese open-weight models, though we think it is unlikely that ByteDance distilled Seed 2.0 Pro or Seed 2.1 Pro.

\subsection{Statistical power}\label{sec:5.2}

Across the accused developers' 30 new-best models released between 2025 and 2026, the lag varies around its time trend with a standard deviation of 2.0 months. About 0.8 months of this variation is a developer-level component, which does not shrink as ByteDance releases more models. Using both of ByteDance's models, Seed 2.0 Pro and Seed 2.1 Pro, our comparison could detect a 5.6-month difference between distillation's benefit and ByteDance's other advantages (80\% power, two-sided 5\% test). This calculation includes the error in the estimates of ByteDance's scores. A comparison based on one ByteDance model would need a 7.0-month difference. No number of ByteDance models could detect a difference below about 3.7 months (Appendix~\ref{app:D}).

\subsection{Upper bound on distillation's benefit}\label{sec:5.3}

The lag difference averaged between ByteDance's two flagship models (i.e. Seed 2.0 Pro and Seed 2.1 Pro) is −0.3 months, with a standard error of 2.01 months. The one-sided 95\% upper bound on distillation's benefit minus ByteDance's other advantages is therefore −0.34 + 1.645 × 2.01 = 3.0 months under the 14-model correction. Under the US-only correction, the bound is 3.6 months:

\begin{equation}
\delta + o \leq 3.0 + c\quad\text{(14-model correction)},\ \delta + o \leq 3.6 + c\ \text{(US-only correction)}.
\label{eq:3}
\end{equation}

If ByteDance did not distill, the data therefore rule out a distillation benefit, plus any organizational weakness at ByteDance, more than 3.0 to 3.6 months larger than the benefit of ByteDance's other advantages. Measuring lag at release would make the bound about one month tighter. Quantiles of the \(t\) distribution, which allow for having only five accused developers with ECI scores, would loosen the bound by 0.1 to 1.0 months (Appendix~\ref{app:D}).

Without organizational weakness (o = 0), equation~\eqref{eq:3} bounds distillation's benefit at 3.0 months plus ByteDance's other advantages. Any positive o tightens the bound on δ by the same number of months, and a negative o loosens it. In the scenarios at 150 and 145, the average lag differences are +1.4 and +5.1 months, so with the standard error of 2.0 months the bound on δ + o rises to about 4.7 + c and 8.4 + c. Because a scenario fixes ByteDance's scores, the uncertainty in those scores could be left out of the standard error, which would lower each bound by about half a month. At 145, a seven-month benefit fits the data even if o exceeds c by up to about 1.4 months.

\subsection{Change in the lag difference between ByteDance's two releases}\label{sec:5.4}

Between ByteDance's two releases, the lag difference rose by 2.2 months, as it would if the accused developers distilled the capabilities that new US models added in early 2026 and ByteDance did not, but the 95\% interval of the change, −3.5 to +8.0 months, includes zero (Appendix~\ref{app:D}).

\subsection{Converting months into training compute}\label{sec:5.5}

We convert months of lag into training compute by analyzing aggregated data of 69 models from 2024--2026 with Epoch compute estimates. Across these 69 models, each tenfold increase in Epoch's training-compute estimate goes with an increase of 7.4 ECI points (95\% CI 5.7--9.1). At 1.35 ECI points per month, an increase of 7.4 points equates to about 5.5 months of progress at the US frontier. On this conversion, a twofold training-compute advantage equates to about 1.6 months, and a fivefold advantage is worth about 3.8 months of progress at the US frontier. This conversion covers mostly pretraining compute and represents a cross-sectional association.

Separately, on 2025--2026 data alone, we calculated a slope of 4.78 ECI points increase per tenfold increase of training compute. On this conversion, a tenfold training-compute advantage (conditional on ByteDance having 10x compute compared to its Chinese counterparts) corresponds to about 3.5 months of US progress based on trends drawn from 2025--2026 data.

We use this conversion to quantify ByteDance's compute advantage over DeepSeek in months. Neither company discloses the training compute of its flagship models; instead, we measure ByteDance's compute advantage in the following two ways.

\begin{enumerate}
\def\labelenumi{\arabic{enumi})}
\item
  Compare training runs. ByteDance's largest disclosed training run used 2.3 to 3.0 times the compute of DeepSeek-V4-Pro's training run, which is worth 2.0 to 2.6 months on this conversion (Section~\ref{sec:3.3} and Table~\ref{tab:6}).
\item
  Compare chips. ByteDance ordered about 4.6 times as many chips as DeepSeek had access to (Section~\ref{sec:3.3}), which is worth about 3.6 months if both companies used the same share of their chips for training. However, ByteDance's chips also serve its chatbot, video, and cloud businesses, meaning its language-model team likely used a smaller share than DeepSeek did, which makes 3.6 months an upper end. We do not know ByteDance's share, so we use Epoch's approximation for Meta, in which its AI lab used about 32 to 43\% of Meta's chips \cite{you2026,epoch2026}. At that share, ByteDance's language-model team had 1.5 to 2.0 times DeepSeek's chips, which is worth 1.0 to 1.6 months. This lower figure is a minimum because it counts all of DeepSeek's chips as available for training, although DeepSeek also serves a chatbot.
\end{enumerate}

Across the two ways, we use about 1 to 3.6 months as ByteDance's compute advantage, the compute part of c in equation~\eqref{eq:2}. The chip figures do not account for ByteDance's weaker H20 chips (Section~\ref{sec:3.3}), but the training-run comparison, which does not rely on chip counts, still falls inside the range of 1 to 3.6 months. With the slope from 2025 and 2026 data alone, the range becomes about 0.6 to 2.4 months, and with the slope for Chinese models alone, about 1.4 to 5.4 months. None of these ratios is the training compute of Seed 2.0 Pro or Seed 2.1 Pro, and c also includes differences other than compute, such as users and staff, that we cannot convert into months.

\section{Organizational weakness}\label{sec:6}

\subsection{How we measure organizational weakness}\label{sec:6.1}

If ByteDance's language-model team is weak in the way Meta's was in 2025, ByteDance's lag relative to the accused developers --- assuming they did in fact distill --- may reflect internal shortfalls within its organization rather than its refusal to distill. Organizational weakness cannot be quantified directly, especially externally, though we attempt to operationalize it in two ways. First, we compare compute with capability; we measure the gap in months (i.e. how far a developer falls behind the capability the compute predicts relative to a developer with less compute) after allowing for compute (Sections~\ref{sec:1} and \ref{sec:5.5}). For example, Meta trailed Anthropic by more than its compute predicts; Meta's gap, after allowing for compute, then measures Meta's organizational weakness relative to Anthropic (Section~\ref{sec:6.2}). Applied to ByteDance and DeepSeek (the leading developer of the two), ByteDance's gap behind DeepSeek after allowing for compute therefore combines DeepSeek's benefit from distillation and any organizational weakness at ByteDance, which equation~\eqref{eq:2} labels δ and o (Section~\ref{sec:6.3}). Second, we compile what has been reported about ByteDance's organization (Section~\ref{sec:6.4}).

\subsection{Meta and Anthropic}\label{sec:6.2}

According to Epoch AI's data, Meta owned 3.7 times the compute that Anthropic used at the end of 2024 and 1.9 times at the end of 2025 --- granted not all of Meta's chips went to its AI lab, Meta Superintelligence Labs \cite{you2026,epoch2026}. We then compare compute used by Meta Superintelligence Labs, which we now refer to as Meta unless stated otherwise, with the compute Anthropic used given Anthropic rents most of its chips. Epoch estimates that Meta, and before June 2025 the teams that formed it, used 1.19 times Anthropic's compute at the end of 2024 and 0.84 times at the end of 2025 \cite{you2026}. Meta's new-best models from Llama 4 Maverick (April 2025) to Muse Wonder (October 2026) trailed Anthropic's best model by 3.70 to 9.27 ECI points \cite{epoch2026a}. After allowing for compute, Meta trailed Anthropic by 6.9 to 9.6 months at Llama 4 Maverick and by 2.3 to 8.4 months in 2026, depending on whether one counts the compute Meta owned or the compute its lab used (Table~\ref{tab:2}). Google's Gemini 1.0 Pro (December 2023) similarly scored 8.67 ECI points below GPT-4, released nine months earlier, while Google owned 3.2 times the compute that OpenAI used \cite{epoch2026,epoch2026a}.

We see the clearest evidence of Meta's organizational weakness when we compare the training compute of Meta's and Anthropic's models. Epoch estimates that Llama 4 Maverick was trained with about a fifteenth of the training compute of Claude 3.7 Sonnet, Anthropic's best model when Maverick was released \cite{epoch2026b}. Meta's decision to train Maverick with far less compute than Anthropic used for Claude 3.7 Sonnet, even though Meta was not compute bound and owned 3.7 times Anthropic's compute, circumstantially suggests some misguided strategic focus broadly relevant to organizational weakness. At 5.5 months of US progress per tenfold of training compute (Section~\ref{sec:5.5}), a fifteenfold compute deficit predicts a gap of about 6.4 months, which is about the gap Maverick had from Claude 3.7 Sonnet. Pound-for-pound, Maverick was just as capable as Anthropic's model; to some degree, Maverick performed as well as you would expect for a model given so little training compute, such that after adjusting for the training compute, Meta's gap at that release was about zero. Once both training compute size and release date timing (i.e. the six weeks between the two releases) were adjusted, Section~\ref{sec:7.1}'s curve roughly places Maverick to lag 3.7 Sonnet by roughly 1.4 months in technical capability, rather than 0. Meta says it codistilled Maverick from Behemoth \cite{meta2025}, so part of Maverick's capability per unit of its own training compute may come from Behemoth's training compute.

Meta's 2025 foundational problem was that it did not turn the compute it owned into a large model that it could release. Its larger model, Llama 4 Behemoth (though it remains unreleased), used about 1.55 times Claude 3.7 Sonnet's training compute by Epoch's estimate. Counting the compute Meta spent on Behemoth instead of Maverick's, Meta trailed Anthropic by about 7.5 months more than compute predicts (Table~\ref{tab:2}). The Wall Street Journal reported in May 2025, citing unnamed people, that Meta had delayed Behemoth because engineers were struggling to improve it \cite{keegan2025}, and Zuckerberg is reported to have said in a 2026 interview that ``The whole shape of the team I had gotten wrong'' \cite{officechai2026}. To hedge, however, Meta is not a clean comparison for distillation, since Bloomberg reported in December 2025 that Meta's lab was ``distilling'' Alibaba's Qwen and other open-source models to train the model that Axios reports became Muse Spark \cite{axios2026,benzinga2025}.

\subsection{ByteDance and DeepSeek}\label{sec:6.3}

We compare ByteDance with DeepSeek because DeepSeek is the accused developer whose compute is best documented (Section~\ref{sec:1}), so that we can estimate how much of the gap between the two developers compute explains. DeepSeek released three new-best models within 60 days of Seed 2.1 Pro: V4-Pro (24 April 2026), V4 Flash 0731 and V4 Pro 0813. On average, the three DeepSeek models trailed the US frontier by 7.9 months, which is about 0.1 months less than Seed 2.1 Pro after the 14-model correction, and 1.8 and 5.5 months less than Seed 2.1 Pro at true scores of 150 and 145 \cite{epoch2026a}. ByteDance's compute advantage over DeepSeek is worth about 1 to 3.6 months (Section~\ref{sec:5.5}). After allowing for compute, ByteDance is therefore about 1.0 to 3.7 months behind DeepSeek at the 14-model correction (standard error about 2.7 months; Appendix~\ref{app:D}), 2.7 to 5.4 months behind at a true score of 150 and 6.4 to 9.1 months behind at 145 (Table~\ref{tab:2}). By equation~\eqref{eq:2}, each of these figures estimates δ + o, the sum of distillation's benefit to DeepSeek and organizational weakness at ByteDance. Appendix~\ref{app:D} gives two checks of these figures.

Distillation is unlikely to have made DeepSeek's models worse, with ECI as the metric, such that we can say its benefit δ is ≥ 0. Thus, each estimate of \(\delta + o\) is also an upper limit on ByteDance's internal organizational weakness (\(o\)), regardless of the size of δ, provided that ByteDance's advantages in users and staff are small; we reasonably cannot convert factors like team size and users. If Seed 2.1 Pro's true score is near 152, organizational weakness at ByteDance relative to DeepSeek is then at most about 1.0 to 3.7 months at the point estimates. That is less than Meta's gap behind Anthropic after allowing for the compute Meta's lab used, at three of the four Meta release points in Table~\ref{tab:2} (Figure~\ref{fig:7} in Appendix~\ref{app:E}). If the true score is near 145, the part of ByteDance's gap that compute does not explain is about as large as Meta's compute-adjusted gap at its largest point; at its largest, Meta's lag reached 6.9 months, and at its lowest, Meta's lag was around 2.3 months.

\begingroup\scriptsize

\begin{longtable}[]{@{}
  >{\raggedright\arraybackslash}p{(\columnwidth - 10\tabcolsep) * \real{0.2189}}
  >{\raggedright\arraybackslash}p{(\columnwidth - 10\tabcolsep) * \real{0.2356}}
  >{\raggedright\arraybackslash}p{(\columnwidth - 10\tabcolsep) * \real{0.1659}}
  >{\raggedright\arraybackslash}p{(\columnwidth - 10\tabcolsep) * \real{0.0962}}
  >{\raggedright\arraybackslash}p{(\columnwidth - 10\tabcolsep) * \real{0.1470}}
  >{\raggedright\arraybackslash}p{(\columnwidth - 10\tabcolsep) * \real{0.1364}}@{}}
\caption[]{The part of each gap that compute does not explain, at 5.5 months of US progress per tenfold of training compute. This part is the trailing developer's gap behind the leading developer plus its compute advantage in months, and for ByteDance it estimates δ + o by equation~\eqref{eq:2}. ``Owned'' is a company's chip stock and ``used'' is a lab's compute. The lower ByteDance chip figures assume that ByteDance's language-model team used the same share of its company's chips as Epoch's median estimates give Meta's AI lab, 32\% at the end of 2024 and 43\% at the end of 2025. Sources: Epoch AI's chip data \cite{you2026,epoch2026}, ECI scores \cite{epoch2026a} and training-compute estimates \cite{epoch2026b}, estimates of DeepSeek's chips \cite{patel2025} and ByteDance's chip orders \cite{williams2024}, ByteDance's disclosed training run \cite{wan2025} and our estimates.}\label{tab:2}\tabularnewline
\toprule\noalign{}
\begin{minipage}[b]{\linewidth}\raggedright
\textbf{Pair (trailing model, release)}
\end{minipage} & \begin{minipage}[b]{\linewidth}\raggedright
\textbf{Compute ratio: company or lab}
\end{minipage} & \begin{minipage}[b]{\linewidth}\raggedright
\textbf{Compute ratio: training run}
\end{minipage} & \begin{minipage}[b]{\linewidth}\raggedright
\textbf{Gap (ECI points; months)}
\end{minipage} & \begin{minipage}[b]{\linewidth}\raggedright
\textbf{Compute advantage in months}
\end{minipage} & \begin{minipage}[b]{\linewidth}\raggedright
Gap not explained by compute, in months
\end{minipage} \\
\midrule\noalign{}
\endfirsthead
\toprule\noalign{}
\begin{minipage}[b]{\linewidth}\raggedright
\textbf{Pair (trailing model, release)}
\end{minipage} & \begin{minipage}[b]{\linewidth}\raggedright
\textbf{Compute ratio: company or lab}
\end{minipage} & \begin{minipage}[b]{\linewidth}\raggedright
\textbf{Compute ratio: training run}
\end{minipage} & \begin{minipage}[b]{\linewidth}\raggedright
\textbf{Gap (ECI points; months)}
\end{minipage} & \begin{minipage}[b]{\linewidth}\raggedright
\textbf{Compute advantage in months}
\end{minipage} & \begin{minipage}[b]{\linewidth}\raggedright
Gap not explained by compute, in months
\end{minipage} \\
\midrule\noalign{}
\endhead
\bottomrule\noalign{}
\endlastfoot
Meta vs Anthropic (Llama 4 Maverick, Apr 2025) & Meta owned 3.7× what Anthropic used; Meta's lab used 1.19× (end of 2024) & Maverick 0.067×; unreleased Behemoth 1.55× & 8.69; 6.4 & 3.1 or 0.4; Maverick −6.4, Behemoth +1.0 & 9.6 or 6.9; Maverick 0.0, Behemoth 7.5 \\
Meta vs Anthropic (Muse Spark, Apr 2026) & Meta owned 1.9×; lab used 0.84× (end of 2025) & No Epoch estimate & 3.70; 2.7 & 1.5 or −0.4 & 4.3 or 2.3 \\
Meta vs Anthropic (Muse Spark 1.1 to 1.3, Jul to Sep 2026) & As above & No Epoch estimate & 8.84 to 9.27; 6.6 to 6.9 & 1.5 or −0.4 & 8.1 to 8.4 or 6.1 to 6.5 \\
Meta vs Anthropic (Muse Wonder, Oct 2026) & As above & No Epoch estimate & 6.69; 5.0 & 1.5 or −0.4 & 6.5 or 4.6 \\
ByteDance vs DeepSeek (Seed 2.1 Pro, Jun 2026, 14-model correction) & Chip orders vs chip access: about 4.6×, or 1.5 to 2.0× at Meta's lab share & Disclosed runs: 2.3 to 3.0× & 0.1; 0.1 & 3.6 or 1.0 to 1.6; 2.0 to 2.6 & 3.7 or 1.0 to 1.7; 2.1 to 2.7 \\
Same pair, US-only correction & As above & As above & 1.0; 0.8 & As above & 4.4 or 1.7 to 2.4; 2.7 to 3.4 \\
Same pair, Seed 2.1 Pro at 150 (scenario) & As above & As above & 2.4; 1.8 & As above & 5.4 or 2.7 to 3.4; 3.8 to 4.4 \\
Same pair, Seed 2.1 Pro at 145 (scenario) & As above & As above & 7.4; 5.5 & As above & 9.1 or 6.4 to 7.1; 7.5 to 8.1 \\
\end{longtable}

\endgroup

\subsection{The public record on ByteDance's organization}\label{sec:6.4}

The public record on ByteDance's language-model organization, though mostly from unnamed sources, shows problems similar in kind to those Zuckerberg identified to blame for Meta's 2025 lag (Appendix~\ref{app:B}, Table~\ref{tab:4}). In a February 2026 report by LatePost, ByteDance's Seed team of more than a thousand people had spent two years and more than ten billion yuan on a foundational model that ranked among China's best, only for it to be quickly overtaken by a model that a team of about a hundred people built with fewer resources \cite{chen2026}. Though LatePost names neither model (i.e. the overtaker and the overtaken) nor the smaller team, it describes early 2025, and the timing fits ByteDance's Doubao-1.5-pro, released on 22 January 2025 \cite{team2025}, and DeepSeek's V3 and R1, released in December 2024 and January 2025 \cite{deepseekai2025,deepseekai2024}. In that same report, LatePost revealed that Seed insiders had previously revealed that training became unstable when Seed scaled up the parameter count for Doubao 2.0 \cite{chen2026}. Chinese outlets also report competition for resources inside ByteDance. For example, Guixingren reported in October 2024 that ByteDance's competing model teams kept resources from being concentrated \cite{yoky2024}, and LatePost reported in February 2026 that Seed's resources disproportionately favored teams with short-term results \cite{chen2026}. In July 2026, however, 36Kr reported that Seed reduced competition between teams after leaders Zhou Chang and Wu Yonghui joined \cite{zhang2026a}.

ByteDance's Seed 2.1 system model card states that, for the first time, ByteDance is putting ``complex needs from daily life, professional productivity, and frontier exploration\ldots ahead of traffic-driven general usage alone'' \cite{seed2026a}. To some extent, we read this as ByteDance largely prioritizing a focus on consumer usage for its earlier models instead of, say, skills the ECI measures; circumstantially this may suggest execution weakness and misguided strategic focus in ByteDance's language-model team in 2024 and 2025, though how many months its organizational weakness cost (if at all) remains unknown and hard to quantify.

\subsection{Interpreting organizational weakness}\label{sec:6.5}

Per equation~\eqref{eq:2}, the greater the organizational weakness at ByteDance, the lower the ceiling of distillation's benefit given ByteDance's lag is fixed by some number of months and that lag can be largely attributed to these two factors.

Equation~\eqref{eq:3}, δ + o ≤ 3.0 + c (14-model correction), when rearranged so that distillation's benefit is isolated, we get δ ≤ 3.0 + c − o. Interpretively, this means that distillation's benefit (δ) can be at most 3.0 months plus the months that ByteDance's compute and other advantages are worth (c) minus the months of progress dragged down by organizational weakness at ByteDance. If we fix it such that compute is ByteDance's only advantage over the accused developers, worth the 1 to 3.6 months we previously estimated over DeepSeek (Section~\ref{sec:5.5}), and that ByteDance is sufficiently well organized where (o = 0), distillation can be worth at most about 4.0 to 6.6 months. However, if ByteDance's organizational weakness cost them as much as Meta's organizational weakness relative to Anthropic, i.e. 2.3 to 6.9 months of progress (Section~\ref{sec:6.3}), distillation's benefit would be at most 4.3 months --- or nothing at the high end of the range. The lag comparison alone therefore cannot tell a larger distillation benefit at a well-organized ByteDance from a smaller one at a poorly organized ByteDance, which is why Section~\ref{sec:7} measures distillation's benefit independent of ByteDance's lag.

\section{Measuring distillation independent of ByteDance's lag}\label{sec:7}

\subsection{Capability per unit of training compute}\label{sec:7.1}

\begin{figure}[tbp]
\centering
\includegraphics[width=1.000\linewidth]{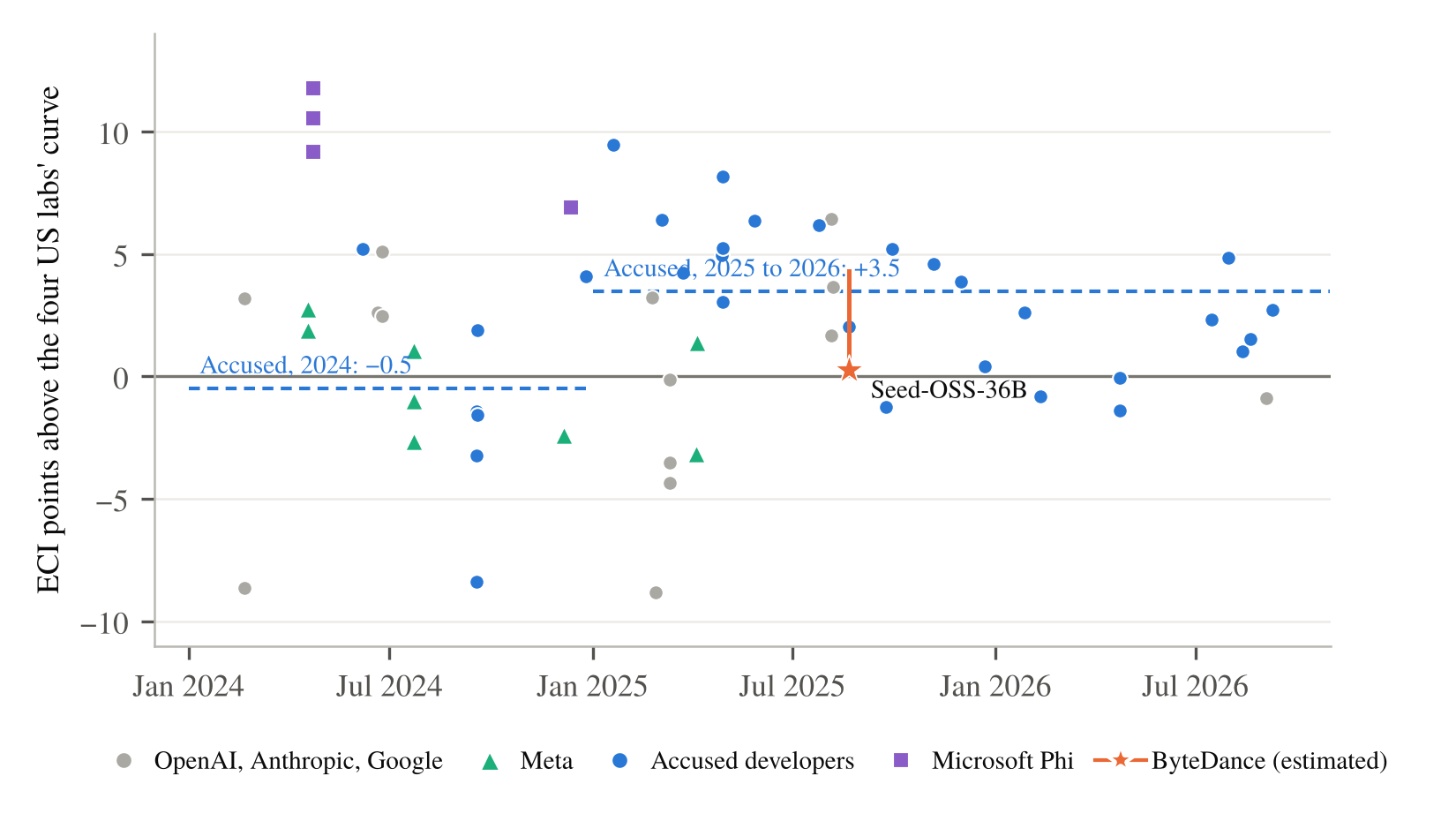}

\caption[]{Capability per unit of training compute, relative to the four large US labs. Each point is a model's ECI score minus the score that the four labs' curve predicts from its training compute and release date. The dashed lines mark the accused developers' averages for 2024 and for 2025 and 2026. The star marks ByteDance's Seed-OSS-36B after the 4.04-point correction, with a line to its uncorrected estimate. Microsoft's Phi models, which were trained partly on text generated by OpenAI's models, sit far above the curve. Sources: Epoch AI's ECI scores \cite{epoch2026a} and training-compute estimates \cite{epoch2026b}, ByteDance's Seed-OSS-36B model card \cite{seed2025a} and our estimates.}\label{fig:5}

\end{figure}

If distillation added capability to the accused developers' models, those models should in theory be more capable than what we would otherwise expect from their training compute given some portion of their capability comes from a teacher's compute (Section~\ref{sec:2}). We therefore measure capability per unit of training compute by first fitting ECI scores on the logarithm of training compute, and on release date, for US models only; we then quantify how far each accused developer's model is above or below this US curve (Figure~\ref{fig:5}). The main reference for the US curve comes from 22 models from four large US labs (i.e. OpenAI, Anthropic, Google, and Meta), which in aggregate, have a slope of 7.2 ECI point increase per every tenfold increase of training compute (Appendix~\ref{app:E}, Table~\ref{tab:10}).

We also, secondarily, use the 31 US models other than Microsoft's Phi models as reference. We leave out the Phi models because they were heavily distilled and trained on text generated by OpenAI's models \cite{abdin2024,abdin2024a}.

The accused developers' 2025 and 2026 models hover around 3.5 ECI points above the four labs' curve on average (95\% CI −0.7 to +6.8), equivalent to about 2.6 months of US progress, and 6.1 points above the curve for US models, excluding Phi (95\% CI +2.0 to +8.6), or 4.5 months. Only four accused developers have compute estimates though, so these intervals are less reliable than they suggest (Appendix~\ref{app:E}). Microsoft's Phi models, on average, hover 6.9 to 11.8 points above the curve; Meta's models hover about 3.2 points below Anthropic's on this measure, or the equivalent of 2.4 months. On Meta specifically, it seems to us its gap behind Anthropic comes from lower capability per unit of training compute in addition to its organizational weakness, i.e. its failures in releasing a large model (Section~\ref{sec:6.2}).

The accused developers' seemingly greater capability per unit of training compute, relative to US models (excluding Microsoft's Phi), varies from year to year and is somewhat unsteady. The accused developers' models sit 0.5 points below the four labs' curve in 2024, 4.6 points above it in 2025, and 1.4 points above it in 2026. The sharp rise in 2025, contextually, followed the release of DeepSeek-R1, which was accused by the joint advisory as having been built with distilled data. Our data, however, cannot explain the fall in 2026. Anthropic's September 2026 report identified more than 151 million exchanges by Alibaba between May and July 2026, but said it was then still introducing new defenses against distillation \cite{anthropic2026a}, so it's unclear whether Anthropic's defenses explain the fall in 2026 and to what extent. Also as a caveat, the 2026 figures rely on a time trend fitted mostly to earlier models given the four labs released only one model with an Epoch compute estimate in 2026.

If all of the accused developers' advantage, relative to US models, is explained by distillation, distillation would be worth about 2.6 to 4.5 months of progress in 2025 and 2026, and less in 2026 alone. Capability per unit of compute can be biased either way (Appendix~\ref{app:E}), so we treat that range as an estimate of distillation's benefit, not an upper limit.

If distillation's benefit increases with the amount of data extracted, developers that extracted more should in theory have a greater capability increase from distillation. Anthropic's September 2026 report quantified and disclosed the total exchanges collected, during the extraction campaigns of varying length (14 to 92 days), by each of the four accused developers that have compute estimates \cite{anthropic2026a}. Fixed to extractions per day of its window, Alibaba collected at least 1.6 million exchanges, DeepSeek 0.9 million, Moonshot 0.25 million, and Zhipu 0.2 million. The four developers (i.e. Alibaba, DeepSeek, Moonshot, and Zhipu) rank in the same order in capability per unit of compute, at +4.7, +3.5, +3.2, and +0.4 points above the four labs' curve, respectively. Lag behind the US frontier, however, does not follow the same order in ranking; in the same order from Alibaba, DeepSeek, Moonshot, and Zhipu, lag behind the US frontier averages 6.0, 6.9, 5.1, and 7.9 months, respectively, with Moonshot not following trend. The data can therefore be interpreted as weakly supporting that extraction of data increases a developer's capability per unit of compute, though the extent to which it decreases lag from the US frontier is unclear. The support is weak given there are only four accused developers, one of which is a teacher, and the reporting windows come after most of the models.

\subsection{What the evidence implies together}\label{sec:7.2}

After allowing for ByteDance's extra compute, ByteDance's gap behind DeepSeek in Section~\ref{sec:6.3} estimates the sum of two quantities, distillation's benefit to DeepSeek and organizational weakness at ByteDance. Section~\ref{sec:7.1} then estimates capability per unit of compute to isolate distillation's benefit on its own, if all of the accused developers' extra capability per unit of compute came from distillation. Thus, subtracting the estimate from Section~\ref{sec:7.1} from the estimate from Section~\ref{sec:6.3} should in theory leave an estimate of organizational weakness at ByteDance, quantified in months. If Seed 2.1 Pro's true score is near the 4-point corrected estimate of 152, ByteDance is about 1.0 to 3.7 months behind DeepSeek after allowing for compute, and a distillation benefit of 2.6 to 4.5 months would explain all of that gap. However, if the true score is near 145, ByteDance is 6.4 to 9.1 months behind DeepSeek after allowing for compute, and the same distillation benefit (i.e. 2.6 to 4.5 months) would leave about 2 to 6.5 months (standard error about 3 months; Appendix~\ref{app:D}) of the lag attributed to organizational weakness, which is about as much as Meta's gap behind Anthropic after allowing for compute --- i.e. 2.3 to 6.9 months (Section~\ref{sec:6.3}).

That 2 to 6.5 month estimation of lag from organizational weakness at true ECI of 145 assumes that all of the accused developers' extra capability per unit of compute comes from distillation. Thus, there are two readings that can be extrapolated from the 6.4 to 9.1 months by which ByteDance trails DeepSeek after allowing for compute. If ByteDance's gap behind DeepSeek comes from organizational weakness specific to ByteDance, distillation is worth the 2.6 to 4.5 months that capability per unit of compute projects, with the rest of the lag attributed to organizational weakness. However, if instead Chinese developers that do not distill typically get much less capability per unit of compute than US developers, DeepSeek's 6.4 to 9.1 months lead over ByteDance would be largely attributed to distillation which then matches ``the critical core'' reading (Section~\ref{sec:9}). The evidence favors the first reading, but weakly. ByteDance's open-weight Seed-OSS-36B sits 0.3 points above the four labs' curve after the 4.04-point correction, and the accused developers' models released in 2024, before DeepSeek-R1, sit 0.5 points below it (Section~\ref{sec:7.1}), so Chinese developers do not appear to get much less capability from their compute than US developers apart from distillation. The accused developers' 2024 models may also include distilled models, because the joint advisory says the campaigns ran since at least late 2024 \cite{national2026}. To further hedge, Seed-OSS-36B is one mid-sized model, and Meta's Llama 4 Maverick, which Meta says it codistilled from Behemoth \cite{meta2025}, also sat near the curve while Meta failed to release a larger model (Section~\ref{sec:6.2}).

To reiterate, we cannot yet tell whether Seed 2.1 Pro's true score is closer to 152 or to 145, though we think its true score lies somewhere within this range (Section~\ref{sec:4.5}, Section~\ref{sec:4.6}). If Chinese developers that do not distill get about as much capability from their compute as US developers, a score in that range fits a distillation benefit of a few months and some organizational weakness at ByteDance per Sections~\ref{sec:6.3} and \ref{sec:7.1}.

\section{Limitations}\label{sec:8}

There are two ways we could be wrong:

\begin{itemize}
\item
  We are miscalibrated in our 3.0 to 3.6-month upper bound.
\item
  Even if our bound is correct, it may have weaker implications on distillation than it initially appears to.
\end{itemize}

Two of the eight limitations we identify below would make the bound understate the true benefits of distillation (the first limitation in Section~\ref{sec:8.1} and the second in Section~\ref{sec:8.2}).

\subsection{Limitations that could make the bound wrong}\label{sec:8.1}

Of the assumptions behind the bound, the one that the public record supports least directly is that ByteDance did not distill. ByteDance's abstention from distillation is supported only by press reports and by a January 2025 statement that covers the post-training of one model, Doubao-1.5-pro. Whether that covers Seed 2.0 Pro and Seed 2.1 Pro is unclear, such that we cannot substantiate if either model was distilled from public evidence alone. If ByteDance trained Seed 2.0 Pro or Seed 2.1 Pro on other models' outputs, distillation also shortened ByteDance's lag. Thus, this would likely mean we understated distillation's benefit as it materially applies to the accused developers (Section~\ref{sec:5}).

The 14 calibration models we used in estimating ByteDance's ECI accounting for overstatement (Section~\ref{sec:4.2}) are open-weight models, except Qwen 3.8 Max; Seed 2.0 Pro and Seed 2.1 Pro are closed. If that difference materially changes our calculated 4.04-point correction our bound can be miscalibrated. For example, if developers of closed models overstate their own models more than developers of open-weight models, we should expect our current correction to be too small. Thus if true, our bound would be too tight and we likely understated distillation's advantages. Inversely, if developers of closed models overstate less, our bound would be too loose. The one closed calibration model, Qwen 3.8 Max, is overstated by 3.85 points, close to the 4.04-point average (Table~\ref{tab:7}). All 14 calibration models also come from accused developers. If distillation raised the calibration models' self-reported scores more than it raised their ECI, part of the 4.04-point correction may already reflect distillation, and the correction could be too large.

Epoch's ECI uses developer-reported results for some older benchmarks \cite{epoch2026a}; we checked the benchmark results behind Epoch's scores for the 14 calibration models, and 114 of their 180 results had no recorded source (Appendix~\ref{app:C}). In Epoch's files, these are Epoch's own runs or results from leaderboards that benchmark creators run, and none of the 180 results behind the 14 models' current scores comes from a developer's report. If developers submitted some of the leaderboard results, Epoch's ECI scores would be inflated, so the 4.04-point correction is too small and ByteDance's corrected scores are too high; if true, we do expect Epoch's scores for the accused developers' new-best models to be similarly inflated such that the lag difference mostly cancels out in theory. It is possible, however, that Epoch's scores are inflated more for one group of models than for the other, in which case we would then be miscalibrated.

ByteDance's model versions and metrics are also different from Epoch's (Section~\ref{sec:4.6}). Seed 2.1 Pro published by ByteDance also has two API builds, one released in June (260628) and an update released in September (260915), and we're unsure if that materially changes how we should view scores from published evaluators. Thus, a correction averaged over the tables of 14 models from five other developers may not fit ByteDance. Section~\ref{sec:4.6} shows how far off the estimate can be if ByteDance's table overstates more than the calibration average.

\subsection{Limitations on what the bound shows}\label{sec:8.2}

We study only one comparison developer. Tencent and Baidu --- large Chinese developers who have also not been accused of distillation by US companies or the US government --- are not included in this study because we found no reported rule or public disclosure of either developer's stance against distillation. We therefore cannot check whether a second developer that claims to not distill trails the US frontier by about as much as the accused developers do. ByteDance's next flagship model, of which we found none as of 1 November 2026, would add a third point to the change test of Section~\ref{sec:5.4} and Appendix~\ref{app:D}, and Section~\ref{sec:10} lists other measurements that would help.

The accusers name some models as trained on collected outputs, such as Alibaba's Qwen 3.5 to 3.7 and Moonshot's Kimi K3 (Table~\ref{tab:3}), but outsiders cannot check these attributions, and we do not know which of the accused developers' other models were trained on US models' outputs. We calculated the bound based on distillation's average benefit across the accused developers' new-best models. Thus, if only some of the accused models trained on collected outputs, distillation's benefit could be larger than our bound suggests.

We can only attribute months of lag to distillation and organizational weakness by indirect measures. Organizational costs are especially hard to quantify, especially given the ByteDance and DeepSeek comparison is the only one with a standard error attached (Section~\ref{sec:6.3}). On ByteDance and DeepSeek, however, the compute figures we use are analysts' estimates or an undated training run not tied to any flagship model. Further, we compare the comparison between ByteDance and DeepSeek to Meta and Anthropic to circumstantially calibrate our estimates; though Meta has reportedly distilled open-weight models, and evidence of ByteDance's organizational weakness comes mostly from unnamed sources unlike Meta.

Calculating capability per unit of compute has a clear limitation: it counts every source of extra capability and does not isolate distillation which would be ideal. Epoch's compute estimates count pretraining only, so more aggressive RL, algorithmic advances such as DeepSeek's, and training small models on a developer's large models would all bump capability per unit of compute (Appendix~\ref{app:E}). A disadvantage specific to Chinese developers, such as worse data, could hide part of a distillation benefit, though Seed-OSS-36B's placement on the four labs' curve may be weak evidence against such a disadvantage at ByteDance (Section~\ref{sec:7.1}).

\section{Implications}\label{sec:9}

The joint NSA, CISA and FBI advisory frames distillation as a ``critical core'' of AI model development for six companies it accuses. The extent of how ``critical'' distillation is remains open; the advisory sets no metric or definition to that end. We broadly interpret the phrase to mean that distillation is worth the equivalent of the accused developers' current lag from the US frontier, which is about seven months. Our reading of the phrase ``critical core'' matches Chhabra's July 2026 remark that the US lead would roughly double without distillation (Section~\ref{sec:1}) \cite{south2026}. In October 2026, the Institute for Progress built the same doubling into its estimate that distillation is worth about 6.5 months (Section~\ref{sec:2}) \cite{fist2026}.

The advisory's phrase may also describe distillation's role in how the accused developers build models, and the White House memorandum stresses cost when it says that distilled models appear to perform comparably on select benchmarks ``at a fraction of the cost'' \cite{white2026}. A benefit that took the form of cheaper development, or of more frequent releases, would not appear in the lag of each model on its release date (Section~\ref{sec:5.1}), so this paper tests only the capability reading.

On this reading, the accused developers would trail the US frontier by about 14 months without distillation; conditional on the five assumptions of Section~\ref{sec:5} being true, this reading fits our data only if ByteDance's non-distillation advantages are worth more than about 4.0 or 3.4 months of capabilities progress under the 14-model correction and US-only correction, respectively. This corresponds to roughly a 4.1 to 5.4-fold training-compute advantage that ByteDance would need over its counterparts, assuming advantage is proportional to about 7.4 ECI points per tenfold of training compute (Section~\ref{sec:5.5}). Across the 95\% confidence interval of that conversion (5.7 to 9.1 ECI points per tenfold), the required training-compute advantage ranges from about 3.1-fold to ninefold. It may be possible ByteDance's reported spending and GPU orders (Section~\ref{sec:3.3}) explain this advantage, though this remains unclear. ByteDance has not disclosed the compute behind Seed 2.0 Pro or Seed 2.1 Pro, however, so our data can neither confirm nor rule out this reading of ``the critical core.'' The Institute for Progress says that distillation's 6.5-month benefit to Chinese developers ``is equivalent to giving China 4x more physical compute'' \cite{fist2026}. ByteDance's disclosed training job used 3.2 to 4.3 times GLM-5's training compute (Section~\ref{sec:3.3}). In the Institute for Progress's model, a 3.2 to 4.3-fold compute advantage for a developer that does not distill is worth about 5.5 to 6.8 months. With the Institute for Progress's values, a 6.5-month distillation benefit and ByteDance's 3.2 to 4.3-fold compute advantage give a lag difference of −0.3 to +1.0 months, which includes our −0.3. The Institute for Progress measures the lag as the gap between trend lines through record-setting US and Chinese models \cite{fist2026}. Our lag difference instead averages the lags of the accused developers' new-best models, so our comparison with the Institute for Progress's figure is approximate. At our point estimate of −0.3 months under the 14-model correction, a 6.5-month benefit requires ByteDance's non-distillation advantages to be worth about 6.8 months. At our point estimate of +0.3 months under the US-only correction, a 6.5-month benefit requires ByteDance's non-distillation advantages to be worth about 6.2 months. ByteDance's flagships are not in the Institute for Progress's Chinese trend line, because Epoch has not scored them.

Our analysis and the Institute for Progress's agree on the size of the lags and disagree on how many months a given compute advantage is worth. The Institute for Progress's model values a fourfold compute advantage at 6.5 months, a value it derived from its 13-month estimate of the US lead without distillation (Section~\ref{sec:2}) \cite{fist2026}, and Section~\ref{sec:5.5} values it at about 3.3 months. Capability per unit of compute gives a check that does not depend on ByteDance. A seven-month benefit would put the accused developers' models about 9 ECI points above US models with the same training compute and release date, about where Microsoft's Phi models sit, while their 2025 and 2026 models sit 3.5 to 6.1 points above (95\% upper limits 6.8 and 8.6 points).

Our 3.0 to 3.6 month bound (i.e. the most by which distillation's benefit could exceed the benefit of ByteDance's other advantages) is measured by ECI points in which ECI takes the average of scores from many kinds of benchmarks. This is to say a distillation benefit concentrated in one skill could be large while barely shifting the ECI. One such skill is agentic coding, which Anthropic says the campaigns in its February 2026 report targeted \cite{anthropic2026b}. Cyber is another such skill. Anthropic's October 2026 post says that Zhipu distilled the cyber capabilities of leading US models while developing GLM-5.3 \cite{anthropic2026e}, and CAISI found GLM-5.3 about four months behind the US frontier on its cyber benchmarks \cite{center2026b}, against a lag at release of 8.1 months on the ECI (6.2 months by the measure in Table~\ref{tab:9}). Because CAISI's benchmarks and lag measure differ from ours, this gap is weak evidence of a distillation benefit concentrated in cyber.

A distillation benefit of one to three months would still be large. Following the conversion set in Section~\ref{sec:5.5}, one to three months would be worth about as much as a 1.5 to 3.5-fold advantage in training compute. A comparison with ByteDance cannot detect a benefit that small, and the lag difference of −0.3 months does not show that the 2026 extraction campaigns produced no capability gain.

The Institute for Progress finds that countering distillation would add more to the US lead than limited compute controls in the short term \cite{fist2026}. The Institute for Progress still calls compute controls the more important intervention overall \cite{fist2026}. In the Institute for Progress's model, the months that counter-distillation policies add are proportional to distillation's benefit, which is 6.5 months at today's estimated 16-fold compute ratio \cite{fist2026}. We do not evaluate sanctions, export controls, or the legal case against the 2026 extraction campaigns in this paper. Much of the legal case relates to fraud and terms-of-service violations \cite{bearman2026,khawam2026}, whose seriousness does not depend on the size of the capability benefit that this paper studies.

If distillation is worth about one to four and a half months, as our point estimates suggest, the months that counter-distillation policies add are proportionally smaller than in the Institute for Progress's model.

We also measure only models released through 2026, and it is unclear to what extent stopping distillation from US models would slow the accused developers in the future. This depends on whether Chinese developers use strong open-weight Chinese models as a substitute, how effective this may be, and whether developers can successfully use techniques in the future that extract reasoning traces from APIs that hide them, as Anthropic says Moonshot and DeepSeek did in 2026 \cite{anthropic2026a,panfilov2026}.

\section{Conclusion}\label{sec:10}

After correcting for the average amount by which developers' own tables overstated 14 Chinese models relative to Epoch's ECI scores, ByteDance trails the US frontier by about as much as the accused developers do. Given ByteDance is faithful to its commitment in not distilling, distillation shortened the accused developers' lag by at most 3.0 to 3.6 months more than ByteDance's other advantages shortened ByteDance's lag, relative to the US frontier; ByteDance's 2026 flagship models trailed the US frontier by about 0.3 months less than the accused developers' new-best models. We then outline three possible explanations: that it's inaccurate to call distillation a ``critical core'' in AI development (i.e. it is less effective in capability uplift than our seven-month reading of the joint NSA, CISA and FBI advisory implies), that ByteDance's other advantages, such as compute, offset a larger benefit from distillation, or that ByteDance distilled its models despite their pledge against distillation, which we consider the least likely of the three for the reasons in Section~\ref{sec:3.2}.

Because ByteDance appears to have more compute than DeepSeek (Section~\ref{sec:5.5}), equal lags mean that distillation's benefit to DeepSeek and any organizational weakness at ByteDance together offset ByteDance's compute advantage. Capability per unit of training compute puts distillation's benefit at about 2.6 to 4.5 months in 2025 and 2026, if distillation explains all of the accused developers' advantage on that measure. That is enough to explain why ByteDance is not ahead of DeepSeek if Seed 2.1 Pro's true score is near 152, and it leaves about 2 to 6.5 months of organizational weakness if the true score is near 145. At the point estimates, distillation is worth a few months to the accused developers, short of the seven months that ``the critical core'' implies on our reading. Seven months lies above both 95\% intervals for capability per unit of compute, but the lag comparison does not exclude it.

We would need further empirical tests and published measurements to accurately assess, to the degree possible, how much distillation matters in capability uplift. For example:

\begin{enumerate}
\def\labelenumi{\arabic{enumi}.}
\item
  Anthropic should publish information relevant for replication on its previous research stating distillation provided ``significant uplift'' (e.g. training configurations), and the SWE-bench Verified score of the model in its October 2026 experiment when trained without Claude Opus 4.8's transcripts (Section~\ref{sec:3.1}).
\item
  Epoch AI should release an ECI score for ByteDance's Seed 2.1 Pro. After the correction for overstatement, the estimates for Seed 2.1 Pro are 151.4 and 152.3 points, dependent on the correction method (Table~\ref{tab:1}).
\item
  ByteDance should disclose the training compute of its flagship models, so that the compute part of c could be measured directly instead of through chip orders and an undated training run.
\item
  If extracted reasoning traces, such as Claude Opus 4.6 and 4.7 transcripts that Anthropic says were used to train Qwen 3.5 to 3.7 \cite{anthropic2026a}, supply much of distillation's capability uplift, we should expect to see evidence of this effect in benchmark performance. Anthropic reported in October 2026 that, once its new defenses were fully in place, distillers extracted 10 to 100 times fewer reasoning tokens from Claude than before \cite{anthropic2026e}. In theory, we should then expect future models from accused developers, if they rely heavily on extracted reasoning data, to fall further behind ByteDance on reasoning-heavy tasks in models trained after these defenses took effect. Changes in compute access could confound a comparison of models trained after Anthropic's new defenses, because licensed Nvidia H200 shipments to China began in July 2026 \cite{fist2026}. ByteDance had received about 10,000 H200 chips by mid-August 2026, and the approved buyers also include Alibaba, one of the accused developers \cite{fist2026}.
\end{enumerate}

\section*{Acknowledgments}

We would like to thank Michael Chen and Cheryl Wu for giving us extensive feedback and for our lovely discussions.

\section*{LLM Use Declaration}

Generative AI tools were used to run calculations for analysis, gather sources, and check analysis. LLMs were used minimally for editing and structuring for the writing of the manuscript.

\appendix
\titleformat{\section}{\normalfont\large\bfseries}{Appendix \thesection}{0.6em}{}

\FloatBarrier
\section{The accusation documents}\label{app:A}

We searched 21 accuser and government documents dated from October 2024 to September 2026 to see whether ByteDance was mentioned. Of the documents we looked at, seven were from OpenAI, seven from Anthropic, five from Google's Threat Intelligence Group, with the remaining two OSTP's NSTM-4 memorandum and the joint advisory of the NSA, CISA, and FBI. ByteDance is not mentioned once in all 21 documents.

\begingroup\footnotesize

\begin{longtable}[]{@{}
  >{\raggedright\arraybackslash}p{(\columnwidth - 8\tabcolsep) * \real{0.0798}}
  >{\raggedright\arraybackslash}p{(\columnwidth - 8\tabcolsep) * \real{0.1631}}
  >{\raggedright\arraybackslash}p{(\columnwidth - 8\tabcolsep) * \real{0.1788}}
  >{\raggedright\arraybackslash}p{(\columnwidth - 8\tabcolsep) * \real{0.3076}}
  >{\raggedright\arraybackslash}p{(\columnwidth - 8\tabcolsep) * \real{0.2707}}@{}}
\caption[]{The 15 accusation and policy documents of February to September 2026. Scale figures and statements are quoted or summarized from each document, and ``None'' means the document gives none. Sources as cited in each row.}\label{tab:3}\tabularnewline
\toprule\noalign{}
\begin{minipage}[b]{\linewidth}\raggedright
\textbf{Date}
\end{minipage} & \begin{minipage}[b]{\linewidth}\raggedright
\textbf{Document}
\end{minipage} & \begin{minipage}[b]{\linewidth}\raggedright
\textbf{Developers named}
\end{minipage} & \begin{minipage}[b]{\linewidth}\raggedright
\textbf{Scale figures}
\end{minipage} & \begin{minipage}[b]{\linewidth}\raggedright
\textbf{Models attributed; statement on capability}
\end{minipage} \\
\midrule\noalign{}
\endfirsthead
\toprule\noalign{}
\begin{minipage}[b]{\linewidth}\raggedright
\textbf{Date}
\end{minipage} & \begin{minipage}[b]{\linewidth}\raggedright
\textbf{Document}
\end{minipage} & \begin{minipage}[b]{\linewidth}\raggedright
\textbf{Developers named}
\end{minipage} & \begin{minipage}[b]{\linewidth}\raggedright
\textbf{Scale figures}
\end{minipage} & \begin{minipage}[b]{\linewidth}\raggedright
\textbf{Models attributed; statement on capability}
\end{minipage} \\
\midrule\noalign{}
\endhead
\bottomrule\noalign{}
\endlastfoot
12 Feb 2026 & OpenAI, memo to the House Select Committee on the CCP \cite{openai2026a} & DeepSeek; ``several major Chinese LLM providers'' (unnamed) & Access through ``obfuscated third-party routers''; no counts & None; usage ``consistent with ... creating competitor models through distillation'' \\
12 Feb 2026 & Google Threat Intelligence Group (GTIG), AI Threat Tracker \cite{google2026} & None & One campaign of ``over 100,000 prompts'' coercing reasoning traces & None \\
23 Feb 2026 & Anthropic, ``Detecting and preventing distillation attacks'' \cite{anthropic2026b} & DeepSeek, Moonshot, MiniMax & ``over 16 million exchanges with Claude through approximately 24,000 fraudulent accounts'': DeepSeek over 150,000, Moonshot over 3.4 million, MiniMax over 13 million & None; ``these advancements depend in significant part on capabilities extracted from American models'' \\
23 Feb 2026 & Frontier Model Forum, issue brief ``Adversarial Distillation'' \cite{forum2026} & None & None & None; says distilled models ``retain strong coding abilities'' while learning little of their source models' safety training \\
16 Apr 2026 & House Select Committee on the CCP, ``Buy What It Can, Steal What It Must'' \cite{house2026} & None on the summary page & ``industrial-scale fraud'' & None \\
23 Apr 2026 & OSTP, NSTM-4 \cite{white2026} & None & None & None; such models ``do not replicate the full performance of the original'' but appear comparable ``on select benchmarks at a fraction of the cost'' \\
24 Apr 2026 & State Department cable to diplomatic and consular posts worldwide, as reported by Reuters \cite{satter2026} & DeepSeek, Moonshot, MiniMax & None reported & None; repeats NSTM-4's benchmark statement \\
5 Jun 2026 & White House, NSPM-11, Sec. 4(c) \cite{the2026} & None & None & None; 120-day tasking for partnerships against ``malicious distillation attacks'' \\
10 Jun 2026 & Anthropic, letter to the Senate Banking Committee \cite{anthropic2026c} & Alibaba-affiliated operators & ``more than 28.8 million exchanges with Claude through almost 25,000 fraudulent accounts,'' 22 April to 5 June 2026 & None; ``the largest known distillation attack on Anthropic to date'' \\
22 Jul 2026 & Michael Kratsios (OSTP Director), post on X \cite{kratsios2026} & Moonshot & None & K3, from ``Anthropic's Fable'' \\
22 Jul 2026 & Scott Bessent (Treasury Secretary), post on X \cite{bessent2026} & None & None & None; sanctions and Entity List designations ``will be on the table'' \\
8 Sep 2026 & NSA, CISA and FBI, joint advisory AA26-251A \cite{national2026} & DeepSeek, Moonshot, Alibaba, MiniMax, StepFun, Z.AI; the tactics section adds ``and other China-based AI companies'' & ``billions of tokens across millions of exchanges/requests from U.S. frontier AI models'' since at least late 2024 & Kimi-K3 (``Claude Fable 5 data''), Kimi-K2, DeepSeek R1 and V3, Alibaba's Qwen family, MiniMax M2, Step 4, an unnamed Z.AI model; ``the critical core'', with no evidence, effect size or cost figure \\
8 Sep 2026 & GTIG, ``From Prompting to Autonomy'' \cite{google2026a} & None & Distillation campaigns against Google's AI models, some of more than 100 million prompts & None \\
10 Sep 2026 & Anthropic, ``Detecting and countering misuse of AI: September 2026'' \cite{anthropic2026a} & Alibaba, Moonshot, DeepSeek, Zhipu, Xiaomi, SenseTime, MiniMax & Alibaba over 151 million (May--July 2026); Moonshot over 23 million (May--July 2026); DeepSeek over 12.1 million (14 days); Zhipu over 3.4 million (17 days); Xiaomi over 400,000 (20 days); no count for SenseTime or MiniMax; no total & Qwen 3.5, 3.6 and 3.7, from Claude Opus 4.6 and 4.7 reasoning transcripts; ``significant uplift'' with no numbers \\
30 Sep 2026 & OpenAI, ``Disrupting a coordinated model-distillation campaign'' \cite{openai2026} & Moonshot (``individuals associated with Moonshot AI'') & More than 15,000 users, 1--28 July 2026 & None \\
\end{longtable}

\endgroup

\FloatBarrier
\section{ByteDance's record}\label{app:B}

Appendix~\ref{app:B} consists of three tables. Table~\ref{tab:4} compares reports, gathered from publicly-available information, on Meta's and ByteDance's AI organizations (Section~\ref{sec:6.4}); Table~\ref{tab:5} lists general information on ByteDance's access to other developers' models, its stated practice on distillation, and its model releases (Section~\ref{sec:3.2}); Table~\ref{tab:6} compares ByteDance's chips, training runs, revenue, app users and staff with those of five Chinese developers accused of distillation (Section~\ref{sec:3.3}).

\begingroup\footnotesize

\begin{longtable}[]{@{}
  >{\raggedright\arraybackslash}p{(\columnwidth - 4\tabcolsep) * \real{0.1717}}
  >{\raggedright\arraybackslash}p{(\columnwidth - 4\tabcolsep) * \real{0.4141}}
  >{\raggedright\arraybackslash}p{(\columnwidth - 4\tabcolsep) * \real{0.4141}}@{}}
\caption[]{The public record on Meta's and ByteDance's AI organizations, 2025 and 2026. Cells give the date, the source and the source's basis, and ``unnamed'' marks a report that relies on unnamed sources. The rows set the same kinds of evidence side by side and do not imply that the two records are equal in size or reliability.}\label{tab:4}\tabularnewline
\toprule\noalign{}
\begin{minipage}[b]{\linewidth}\raggedright
\end{minipage} & \begin{minipage}[b]{\linewidth}\raggedright
\textbf{Meta}
\end{minipage} & \begin{minipage}[b]{\linewidth}\raggedright
\textbf{ByteDance}
\end{minipage} \\
\midrule\noalign{}
\endfirsthead
\toprule\noalign{}
\begin{minipage}[b]{\linewidth}\raggedright
\end{minipage} & \begin{minipage}[b]{\linewidth}\raggedright
\textbf{Meta}
\end{minipage} & \begin{minipage}[b]{\linewidth}\raggedright
\textbf{ByteDance}
\end{minipage} \\
\midrule\noalign{}
\endhead
\bottomrule\noalign{}
\endlastfoot
\textbf{Team structure, as described by leadership or the press} & Zuckerberg, 2026 interview (reported): Llama effort run like Meta's feed and ads work, ``many hundreds or thousands of people'' \cite{officechai2026} & LatePost, Feb 2026 (unnamed): team of 1,000+ spent more than RMB 10 billion over two years and was overtaken by a team of about 100 \cite{chen2026} \\
\textbf{Leadership changes and reorganizations} & Alexandr Wang chief AI officer from Jun 2025. Meta Superintelligence Labs split into four groups, 19 Aug 2025 (Wang's memo, confirmed by Meta) \cite{nelson2025} & Wu Yonghui took charge of Seed in early 2025, and Zhu Wenjia and the language-model groups moved to report to him (LatePost, unnamed) \cite{chen2026} \\
\textbf{Departures and cuts} & About 600 AI roles cut, 22 Oct 2025 (Axios, from Wang's memo) \cite{axios2025} & Nearly 70 technical staff left Seed in the year to Apr 2026, nearly 30 for Tencent (IT Home, unnamed) \cite{home2026b} \\
\textbf{Delays} & Behemoth delayed, May 2025 (WSJ, unnamed), and still unreleased \cite{epoch2026b,keegan2025} & Unstable training when scaling Doubao 2.0 and ``technical debt'' (LatePost, unnamed) \cite{chen2026}. Doubao 2.2 delayed from Aug 2026 (IT Home, unnamed) \cite{it2026} \\
\textbf{Employee data capture, stated priorities and legal cases} & Keystroke and screen capture of employees for agent training from Apr 2026. Meta says the data is ``not used for any other purpose'' \cite{ropek2026} & Seed2.1 card: for the first time puts ``complex needs from daily life, professional productivity, and frontier exploration'' at the center of development, ``ahead of traffic-driven general usage alone'' \cite{seed2026a}. 2024 intern case: breach of contract, 500,000 yuan, under appeal \cite{fan2024,lei2026} \\
\textbf{Leadership statements about lagging} & Zuckerberg (reported): ``with Llama 4, we basically fell off the trajectory'' \cite{officechai2026} & Liang Rubo, 6 Aug 2026: leading overseas models widened their lead over ByteDance's language models in the first half of 2026 (Beijing News) \cite{luo2026} \\
\textbf{Strongest recent results} & Muse Wonder, Oct 2026: 5.5 months behind the US frontier, Meta's smallest lag since Llama 3.1 in Jul 2024 \cite{epoch2026a} & Seedance 2.5 first on Artificial Analysis image-to-video, 1 Nov 2026 \cite{analysis2026}. Volcano Engine 49.5\% of China's enterprise model-API calls on public clouds, 2025 (IDC) \cite{xiaoxi2026} \\
\end{longtable}

\endgroup

Various reports offer different explanations on why ByteDance does not distill. The Information reported one reason, according to individuals close to ByteDance, is related to ByteDance's ``complicated history with the U.S. government,'' referring to TikTok \cite{osawa2026}. Conversely, Guixingren's sources maintained TikTok carried ``almost zero'' weight in ByteDance's decision against distillation practices \cite{luo2026a}. At an all-staff meeting on 6 August 2026, CEO Liang Rubo said that an outside report attributing ByteDance's in-house approach to external pressure was a ``guess,'' and that the real reason was to delay gratification and build a strong technical foundation, which he called key to reaching AGI \cite{luo2026}. Both ByteDance flagship models we used in this paper, Seed 2.0 Pro (14 February 2026) and Seed 2.1 Pro (23 June 2026), were released before the July 2026 meeting described in Section~\ref{sec:3.2} \cite{luo2026a,osawa2026}. It is therefore not known whether ByteDance's in-house rule against distillation applied when the two models were trained; whether open-weight teachers like DeepSeek-R1 were used in any part of pre-training or post-training is also unclear.

\begingroup\footnotesize

\begin{longtable}[]{@{}
  >{\raggedright\arraybackslash}p{(\columnwidth - 6\tabcolsep) * \real{0.1386}}
  >{\raggedright\arraybackslash}p{(\columnwidth - 6\tabcolsep) * \real{0.0894}}
  >{\raggedright\arraybackslash}p{(\columnwidth - 6\tabcolsep) * \real{0.6508}}
  >{\raggedright\arraybackslash}p{(\columnwidth - 6\tabcolsep) * \real{0.1212}}@{}}
\caption[]{ByteDance's record on access to other developers' models, rules on distillation, practices and model releases, 2023 to 2026.}\label{tab:5}\tabularnewline
\toprule\noalign{}
\begin{minipage}[b]{\linewidth}\raggedright
\textbf{Date}
\end{minipage} & \begin{minipage}[b]{\linewidth}\raggedright
\textbf{Kind}
\end{minipage} & \begin{minipage}[b]{\linewidth}\raggedright
\textbf{Event}
\end{minipage} & \begin{minipage}[b]{\linewidth}\raggedright
\textbf{Source}
\end{minipage} \\
\midrule\noalign{}
\endfirsthead
\toprule\noalign{}
\begin{minipage}[b]{\linewidth}\raggedright
\textbf{Date}
\end{minipage} & \begin{minipage}[b]{\linewidth}\raggedright
\textbf{Kind}
\end{minipage} & \begin{minipage}[b]{\linewidth}\raggedright
\textbf{Event}
\end{minipage} & \begin{minipage}[b]{\linewidth}\raggedright
\textbf{Source}
\end{minipage} \\
\midrule\noalign{}
\endhead
\bottomrule\noalign{}
\endlastfoot
Early 2023 & Access & By ByteDance's later account, a smaller experimental model used OpenAI's GPT API & \cite{hu2023} \\
Apr 2023 & Rule & By ByteDance's later account, the model team barred GPT-generated data from training datasets & \cite{he2023,hu2023} \\
2023--early 2024 & Access & ByteDance's Cici, Coze, ChitChop and BagelBell apps run on OpenAI's GPT through a Microsoft Azure license, according to a ByteDance spokesperson & \cite{bakerwhite2024} \\
15 Dec 2023 & Episode & The Verge reports that OpenAI's API was ``relied on to develop its foundational LLM, codenamed Project Seed, during nearly every phase of development''; OpenAI calls ByteDance's use ``minimal'' and suspends ByteDance's account & \cite{he2023,heath2023} \\
Aug--Oct 2024 & Practice & Research models by ByteDance authors outside Seed (LLaVA-OneVision \cite{li2024}, LLaVA-Video \cite{zhang2024} and LLaVA-Critic \cite{xiong2024}) disclose training data generated by GPT-4V and GPT-4o & \\
22 Jan 2025 & Model, rule & Doubao-1.5-pro launch blog: the model's post-training \zh{不使用任何其他模型的数据} (``does not use any data from other models'') & \cite{team2025} \\
Jan--Feb 2025 & Practice & After DeepSeek-R1, LatePost reports, a ByteDance team tried ``DeepSeek's data'' for a smaller reasoning model, and ``the final results were poor'' & \cite{peng2026} \\
May 2025 & Practice & ByteDance Seed's Enigmata study fine-tunes a Qwen2.5-32B research model on puzzle solutions generated by the open-weight DeepSeek-R1 before reinforcement learning, because its authors found ARC puzzles too difficult to learn otherwise & \cite{chen2025} \\
Jun 2025 & Practice & Seed-Coder trains its reasoning variant on solutions ``gathered'' from the open-weight DeepSeek-R1 & \cite{seed2025} \\
4 Sep 2025 & Access & Anthropic bars entities more than 50\% owned by companies headquartered in China & \cite{anthropic2025} \\
Sep 2025 & Practice & UI-TARS-2 uses OpenAI's proprietary GPT-4o as a judge that computes reinforcement-learning rewards on one task & \cite{wang2025} \\
5 Nov 2025 & Access & Trae stops serving Claude and keeps OpenAI, Google and DeepSeek models & \cite{south2025a} \\
14 Feb 2026 & Model & Seed 2.0 Pro (Doubao-Seed-2.0-pro) & \cite{seed2026} \\
23 Jun 2026 & Model & Seed 2.1 Pro (Doubao 2.1 Pro) & \cite{seed2026a,xinhua2026} \\
5--6 Aug 2026 & Rule & The Information \cite{osawa2026}, Guixingren \cite{luo2026a}, The Paper \cite{fan2026} and Yicai \cite{l2026} report Zhang Yiming's rule against distillation and its extension to open-weight models; CEO Liang Rubo addresses ByteDance's mid-year all-staff meeting \cite{luo2026} & \\
30 Aug 2026 & Model & Doubao 2.2, planned for August, reported delayed to improve coding, tool use and agentic ability & \cite{it2026} \\
To 1 Nov 2026 & Model & No new numbered ByteDance flagship text model found after 23 June 2026; ByteDance released a 15 September 2026 build of Seed 2.1 Pro (260915) and updated its auto-updating API model Doubao-Seed-Evolving, launched with Seed 2.1, in July, August and September 2026 \cite{engine2026} & Our search \\
\end{longtable}

\endgroup

To preface, it is unclear how much differences in users, staff, and revenue affect capability progress, especially quantified in months. ByteDance has more app users and a larger model team than any accused developer with a disclosed figure in Table~\ref{tab:6}, which could shorten ByteDance's lag; however, Moonshot, which had the fewest app users of the three accused developers in QuestMobile's top 10, released the accused developers' highest-scoring model, Kimi K3 \cite{epoch2026a,keji2026}. Nearly 70 members of technical staff reportedly left ByteDance's Seed team in the year to April 2026, which could lengthen ByteDance's lag, but conversely, accused developers also lost staff, including the head of Alibaba's Qwen team in March 2026 \cite{home2026b,tech2026}. ByteDance's AI work spans a consumer chatbot app (Doubao), video generation (Seedance) and cloud services (Volcano Engine) \cite{deng2026,luo2026}, while Z.ai earned 86.5\% of its revenue in the first half of 2026 by selling access to its models through its open platform and API \cite{co2026}. Thus, ByteDance's company-wide figures are likely to overstate the resources behind its LLMs compared to Z.ai, which may imply ByteDance's non-distillation advantage over the accused developers is smaller than suggested.

\begingroup\scriptsize

\begin{longtable}[]{@{}
  >{\raggedright\arraybackslash}p{(\columnwidth - 12\tabcolsep) * \real{0.1119}}
  >{\raggedright\arraybackslash}p{(\columnwidth - 12\tabcolsep) * \real{0.2025}}
  >{\raggedright\arraybackslash}p{(\columnwidth - 12\tabcolsep) * \real{0.1381}}
  >{\raggedright\arraybackslash}p{(\columnwidth - 12\tabcolsep) * \real{0.1285}}
  >{\raggedright\arraybackslash}p{(\columnwidth - 12\tabcolsep) * \real{0.2003}}
  >{\raggedright\arraybackslash}p{(\columnwidth - 12\tabcolsep) * \real{0.1028}}
  >{\raggedright\arraybackslash}p{(\columnwidth - 12\tabcolsep) * \real{0.1159}}@{}}
\caption[]{ByteDance has more app users in China and a larger model team than any accused developer that has a published figure in this table, but we find no source that gives the training compute of its 2026 flagship models. The chip figures in this table differ in kind (i.e. orders, access, deployment) and date, and Nvidia holdings are not reported. Training runs are the largest disclosed pretraining runs of production models, by estimated compute, and Moonshot discloses only the chip type. Revenue figures cover different periods. ByteDance's, DeepSeek's and Moonshot's revenue figures are press reports, and Alibaba does not define its AI-related product revenue. User figures are QuestMobile's \cite{home2026,keji2026} and cover China only, where MiniMax earns less than half of its revenue. Staff are whole-company headcounts in June 2026 for MiniMax, Moonshot and Z.ai. ByteDance's figure is its Seed team (August 2026, including infrastructure and data staff), DeepSeek's is the author count of its V4 report (April 2026), and Alibaba's is a press report of its Qwen team's size (March 2026). ByteDance's base-model figure and Alibaba's figures come from 36Kr's report of 4 March 2026 \cite{deng2026a}. Revenue shares are for the first half of 2026.}\label{tab:6}\tabularnewline
\toprule\noalign{}
\begin{minipage}[b]{\linewidth}\raggedright
\textbf{Developer}
\end{minipage} & \begin{minipage}[b]{\linewidth}\raggedright
\textbf{Reported AI chips}
\end{minipage} & \begin{minipage}[b]{\linewidth}\raggedright
\textbf{Largest disclosed training run of a production model}
\end{minipage} & \begin{minipage}[b]{\linewidth}\raggedright
\textbf{Epoch's compute estimates, 2026 new-best models (FLOP) \cite{epoch2026b}}
\end{minipage} & \begin{minipage}[b]{\linewidth}\raggedright
\textbf{Revenue from AI products (latest reported)}
\end{minipage} & \begin{minipage}[b]{\linewidth}\raggedright
\textbf{Monthly users of main app in China, June 2026}
\end{minipage} & \begin{minipage}[b]{\linewidth}\raggedright
\textbf{Staff}
\end{minipage} \\
\midrule\noalign{}
\endfirsthead
\toprule\noalign{}
\begin{minipage}[b]{\linewidth}\raggedright
\textbf{Developer}
\end{minipage} & \begin{minipage}[b]{\linewidth}\raggedright
\textbf{Reported AI chips}
\end{minipage} & \begin{minipage}[b]{\linewidth}\raggedright
\textbf{Largest disclosed training run of a production model}
\end{minipage} & \begin{minipage}[b]{\linewidth}\raggedright
\textbf{Epoch's compute estimates, 2026 new-best models (FLOP) \cite{epoch2026b}}
\end{minipage} & \begin{minipage}[b]{\linewidth}\raggedright
\textbf{Revenue from AI products (latest reported)}
\end{minipage} & \begin{minipage}[b]{\linewidth}\raggedright
\textbf{Monthly users of main app in China, June 2026}
\end{minipage} & \begin{minipage}[b]{\linewidth}\raggedright
\textbf{Staff}
\end{minipage} \\
\midrule\noalign{}
\endhead
\bottomrule\noalign{}
\endlastfoot
ByteDance & About 230,000 Hopper GPUs ordered in 2024, including H20s (analyst estimate) \cite{williams2024}; also rents Nvidia GPUs abroad \cite{shilov2026} & 9,600 Hopper GPUs (three-month job, described in 2025) \cite{wan2025} & No estimate; nothing disclosed & Model-access sales about RMB1.5 billion in 2025; Seedance video model over RMB1 billion a month by mid-2026 \cite{deng2026} & 382 million (Doubao) & About 2,000 (Seed team \cite{yuntoutiao2026}; nearly 1,000 in its base-model team, 36Kr, March 2026) \\
Alibaba & No Nvidia count; over 100,000 of its own Zhenwu chips deployed on its public cloud \cite{alibaba2026a} & 2,300+ GPUs (unnamed model, 2024 or earlier) \cite{qian2024} & No estimate & AI-related product revenue RMB12.4 billion, April to June 2026 \cite{alibaba2026} & 167 million (Qwen) & More than 100 (Qwen team; a few hundred in Tongyi Lab; 36Kr, March 2026) \\
DeepSeek & Access to about 50,000 Hopper GPUs of mixed types (analyst estimate, January 2025) \cite{patel2025} & 2,048 H800s (V3, 2024) \cite{deepseekai2024} & V4 Flash 0731: 2.5 × 10\textsuperscript{24}; V4-Pro and V4 Pro 0813: 9.7 × 10\textsuperscript{24}; V4.1 Flash: 4.3 × 10\textsuperscript{24} & About RMB475 million, January to July 2026 \cite{ai2026}; over US\$1 billion annualized by September \cite{home2026a} & 130 million & 270 (report authors) \cite{deepseekai2026} \\
MiniMax & No count; buys cloud computing from Alibaba Cloud \cite{minimax2026a} & 1,500 to 2,500 H800s (MiniMax-01, January 2025) \cite{minimax2025} & No estimate & US\$116.6 million, first half of 2026 \cite{minimax2026} & Below 7.3 million (not in top 10) & 568 \cite{minimax2026} \\
Moonshot & About 20,000 Hopper GPUs through Alibaba (press report, July 2026) \cite{hawkins2026} & H800s, count not stated (K2.5, January 2026) \cite{team2026,team2025a} & K2.5: 5.8 × 10\textsuperscript{24}; K3: 2.0 × 10\textsuperscript{25} (speculative) & About US\$200 million annualized, April 2026 \cite{sun2026} & 7.3 million (Kimi) & About 300 (press report) \cite{sun2026} \\
Z.ai & Over 100,000 domestic chips for serving models; relies on third parties for computing \cite{co2026} & Not stated & GLM-5: 6.8 × 10\textsuperscript{24} & RMB953.9 million, first half of 2026 \cite{co2026} & Below 7.3 million (not in top 10) & 981 \cite{co2026} \\
\end{longtable}

\endgroup

\FloatBarrier
\section{Estimating ECI scores from developers' own tables}\label{app:C}

\begin{figure}[tbp]
\centering
\includegraphics[width=0.829\linewidth]{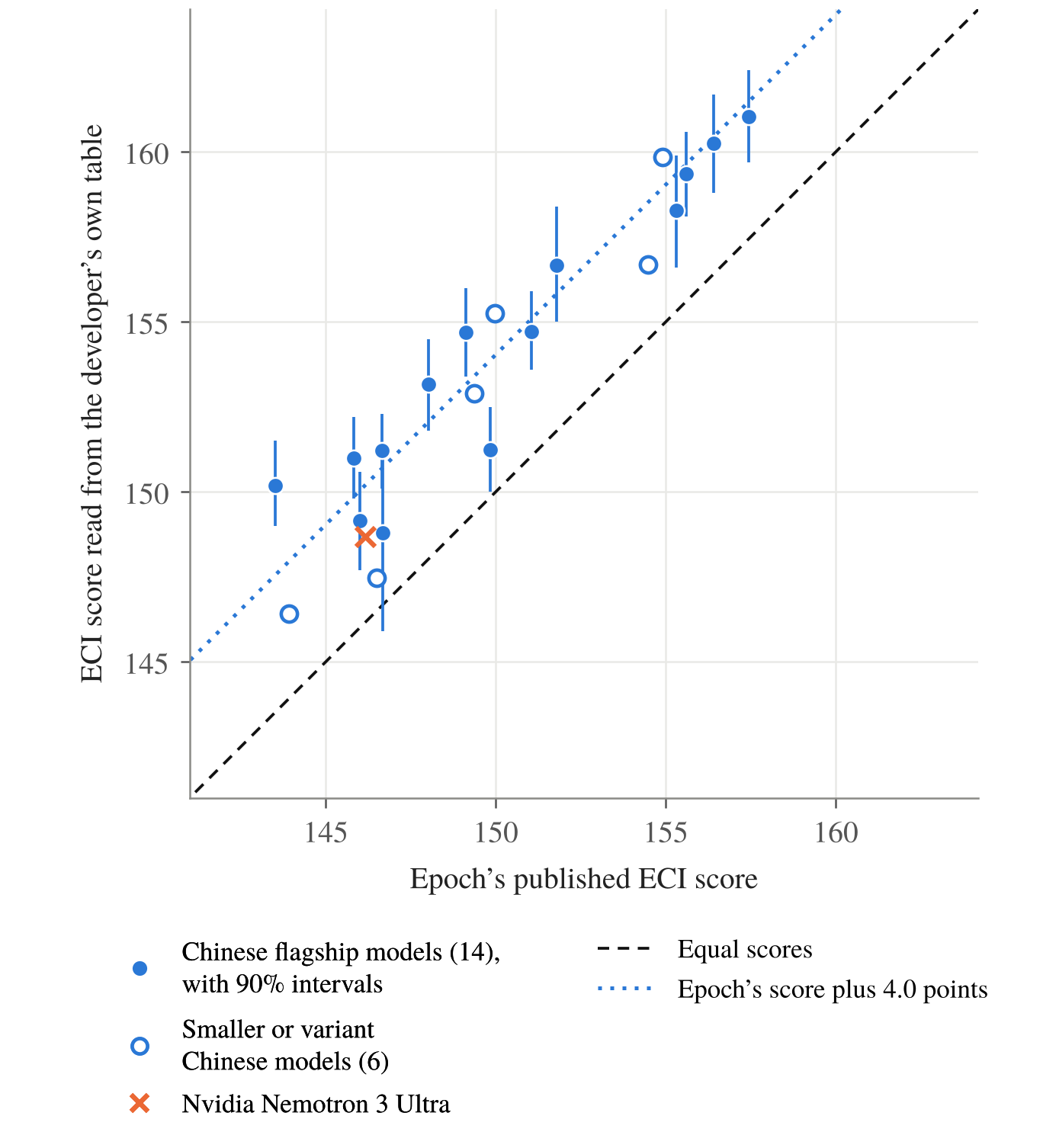}

\caption[]{Averaged in aggregate, Chinese developers tend to score their own models' capabilities about 4 ECI points above Epoch's published score. This figure plots self-reported scores and the estimates from developers' tables against the corresponding Epoch ECI scores. Filled circles: 14 Chinese flagship models, with 90\% bootstrap intervals. Open circles: six smaller or variant Chinese models not considered in calculating the 4.04 ECI overestimation. Orange cross: Nvidia's Nemotron 3 Ultra, estimated from scores published on Nvidia's tables. The black dashed line marks where the estimated score equals Epoch's score; the blue dotted line is Epoch's score plus 4.0 points, the average overstatement of the 14 flagship models. About 0.6 of those 4.0 points came from our method of estimation. Sources: Hugging Face model cards, 9 October 2026; Epoch AI.}\label{fig:6}

\end{figure}

Table~\ref{tab:7} lists the 14 flagship calibration models (labeled F in the Set column), six smaller or variant models (labeled S) and Nvidia's Nemotron 3 Ultra (labeled US). ``Comparators'' is the number of comparison models in the developer's publicly-disclosed tables, with the range of their Epoch scores recorded correspondingly. Rows is the number of benchmark rows used, and Rank is the position of the developer's own model among the models in its table when the models are ordered by the extent of overstatement. Figure~\ref{fig:6} plots each model's score as estimated from its developer's table against Epoch's score for the same model, and the 14 flagship models (filled circles) are on average plotted about 4 ECI points above the dashed line where the two scores are equal. For the 14 calibration models, 114 of the 180 results behind Epoch's scores of 1 November 2026 have no recorded source in Epoch's files. Of these 114 results, 85 are from Epoch's own runs and 29 are results that Epoch takes from external leaderboards.

\begingroup\scriptsize

\begin{longtable}[]{@{}
  >{\raggedright\arraybackslash}p{(\columnwidth - 16\tabcolsep) * \real{0.2083}}
  >{\raggedright\arraybackslash}p{(\columnwidth - 16\tabcolsep) * \real{0.1136}}
  >{\raggedright\arraybackslash}p{(\columnwidth - 16\tabcolsep) * \real{0.0783}}
  >{\raggedright\arraybackslash}p{(\columnwidth - 16\tabcolsep) * \real{0.1515}}
  >{\raggedright\arraybackslash}p{(\columnwidth - 16\tabcolsep) * \real{0.0707}}
  >{\raggedright\arraybackslash}p{(\columnwidth - 16\tabcolsep) * \real{0.1641}}
  >{\raggedright\arraybackslash}p{(\columnwidth - 16\tabcolsep) * \real{0.0884}}
  >{\raggedright\arraybackslash}p{(\columnwidth - 16\tabcolsep) * \real{0.0707}}
  >{\raggedright\arraybackslash}p{(\columnwidth - 16\tabcolsep) * \real{0.0543}}@{}}
\caption[]{ECI scores estimated from developers' own tables for the calibration models, with Epoch's scores. IRT is equation~\eqref{eq:1} with a 90\% bootstrap interval, and β is the overstatement (estimate minus Epoch's score). Sources: Hugging Face model cards and developers' release pages, 9 October 2026, and Epoch AI \cite{epoch2026a}.}\label{tab:7}\tabularnewline
\toprule\noalign{}
\begin{minipage}[b]{\linewidth}\raggedright
\textbf{Model}
\end{minipage} & \begin{minipage}[b]{\linewidth}\raggedright
\textbf{Released}
\end{minipage} & \begin{minipage}[b]{\linewidth}\raggedright
\textbf{ECI}
\end{minipage} & \begin{minipage}[b]{\linewidth}\raggedright
\textbf{Comparators}
\end{minipage} & \begin{minipage}[b]{\linewidth}\raggedright
\textbf{Rows}
\end{minipage} & \begin{minipage}[b]{\linewidth}\raggedright
\textbf{IRT {[}90\% CI{]}}
\end{minipage} & \begin{minipage}[b]{\linewidth}\raggedright
\(\beta\)
\end{minipage} & \begin{minipage}[b]{\linewidth}\raggedright
\textbf{Rank}
\end{minipage} & \begin{minipage}[b]{\linewidth}\raggedright
\textbf{Set}
\end{minipage} \\
\midrule\noalign{}
\endfirsthead
\toprule\noalign{}
\begin{minipage}[b]{\linewidth}\raggedright
\textbf{Model}
\end{minipage} & \begin{minipage}[b]{\linewidth}\raggedright
\textbf{Released}
\end{minipage} & \begin{minipage}[b]{\linewidth}\raggedright
\textbf{ECI}
\end{minipage} & \begin{minipage}[b]{\linewidth}\raggedright
\textbf{Comparators}
\end{minipage} & \begin{minipage}[b]{\linewidth}\raggedright
\textbf{Rows}
\end{minipage} & \begin{minipage}[b]{\linewidth}\raggedright
\textbf{IRT {[}90\% CI{]}}
\end{minipage} & \begin{minipage}[b]{\linewidth}\raggedright
\(\beta\)
\end{minipage} & \begin{minipage}[b]{\linewidth}\raggedright
\textbf{Rank}
\end{minipage} & \begin{minipage}[b]{\linewidth}\raggedright
\textbf{Set}
\end{minipage} \\
\midrule\noalign{}
\endhead
\bottomrule\noalign{}
\endlastfoot
Kimi K2 Thinking & 2025-11-06 & 146.01 & 4 (145.0--150.0) & 21 & 149.16 {[}147.7--150.6{]} & +3.15 & 1/5 & F \\
GLM-4.7 & 2025-12-22 & 143.51 & 6 (146.0--152.9) & 17 & 150.18 {[}149.0--151.5{]} & +6.67 & 1/7 & F \\
Kimi K2.5 & 2026-01-27 & 148.03 & 4 (146.3--153.4) & 36 & 153.17 {[}151.8--154.5{]} & +5.14 & 1/5 & F \\
GLM-5 & 2026-02-11 & 145.83 & 6 (143.5--153.4) & 17 & 150.99 {[}149.8--152.2{]} & +5.16 & 1/7 & F \\
MiniMax-M2.5 & 2026-02-12 & 146.68 & 5 (146.8--155.2) & 6 & 148.80 {[}145.9--151.4{]} & +2.12 & 1/6 & F \\
Qwen3.5 397B-A17B & 2026-02-13 & 146.65 & 4 (148.0--153.4) & 38 & 151.21 {[}150.1--152.3{]} & +4.56 & 1/5 & F \\
GLM-5.1 & 2026-04-07 & 149.84 & 8 (145.8--156.8) & 17 & 151.25 {[}150.0--152.5{]} & +1.41 & 3/9 & F \\
Qwen 3.6 35B-A3B & 2026-04-14 & 143.93 & 3 (141.8--142.7) & 28 & 146.43 {[}144.7--148.1{]} & +2.50 & 1/4 & S \\
Kimi K2.6 & 2026-04-20 & 151.05 & 4 (148.0--156.8) & 30 & 154.71 {[}153.6--155.9{]} & +3.66 & 1/5 & F \\
Qwen3.6 27B & 2026-04-22 & 146.50 & 4 (142.7--150.1) & 21 & 147.48 {[}146.2--148.9{]} & +0.98 & 2/5 & S \\
DeepSeek-V4-Pro & 2026-04-24 & 149.13 & 5 (149.8--156.8) & 20 & 154.70 {[}153.4--156.0{]} & +5.57 & 1/6 & F \\
Nemotron 3 Ultra & 2026-06-04 & 146.17 & 6 (145.8--151.1) & 32 & 148.68 {[}147.0--150.6{]} & +2.51 & 1/7 & US \\
Kimi K2.7 Code & 2026-06-12 & 149.97 & 3 (151.1--159.1) & 6 & 155.26 {[}153.7--156.8{]} & +5.29 & 1/4 & S \\
GLM-5.2 & 2026-06-16 & 151.78 & 7 (146.9--159.1) & 18 & 156.66 {[}155.0--158.4{]} & +4.88 & 1/8 & F \\
Kimi K3 & 2026-07-16 & 157.45 & 5 (151.8--162.1) & 43 & 161.05 {[}159.7--162.4{]} & +3.60 & 2/6 & F \\
DeepSeek V4 Flash 0731 & 2026-07-31 & 154.49 & 4 (146.1--158.2) & 9 & 156.68 {[}154.9--158.5{]} & +2.19 & 1/5 & S \\
Qwen 3.8 Max & 2026-08-02 & 156.41 & 4 (153.7--162.1) & 29 & 160.26 {[}158.8--161.7{]} & +3.85 & 1/5 & F \\
DeepSeek V4 Pro 0813 & 2026-08-13 & 155.31 & 7 (146.1--162.1) & 10 & 158.29 {[}156.6--159.9{]} & +2.98 & 1/8 & F \\
GLM-5.3 & 2026-08-14 & 155.61 & 7 (151.8--162.1) & 14 & 159.36 {[}158.1--160.6{]} & +3.75 & 1/8 & F \\
Qwen 3.8 27B & 2026-08-14 & 149.38 & 3 (146.5--155.2) & 11 & 152.89 {[}150.8--155.0{]} & +3.51 & 1/4 & S \\
DeepSeek V4.1 Flash & 2026-09-09 & 154.90 & 6 (154.5--162.8) & 18 & 159.84 {[}158.5--161.1{]} & +4.94 & 1/7 & S \\
\end{longtable}

\endgroup

\FloatBarrier
\section{Variation in lags, statistical power, the bound and robustness}\label{app:D}

Table~\ref{tab:8} lists the sources of variance behind the 2.01-month standard error. We also estimate the developer effect τ² and the release noise σ² from the accused developers' 30 new-best models of 2025 and 2026. With a t distribution, the 2.96-month bound becomes 3.94 months at four degrees of freedom (five developers). For Section~\ref{sec:5.2}, the 7.0-month figure applies the same calculation to one ByteDance model. For Section~\ref{sec:6.3}, the variance is 0.63 + 3.54 for one ByteDance model, 1.09 for error in Seed 2.1 Pro's score (the 1.41-point spread of the overstatement in Table~\ref{tab:7}, divided by 1.35 points per month and squared) and 0.63 + 1.18 for DeepSeek's three models; this totals 7.07 and gives a standard error of 2.66 months. For Section~\ref{sec:7.2}, combining 2.66 months with the 1.25 to 1.42-month standard error of the capability-per-compute estimate (from the 95\% intervals in Table~\ref{tab:10}) gives 2.94 to 3.02 months, provided the two errors are independent.

We adjusted the window from 60 days to 30, 45, 90, and 120 days before or after each ByteDance model for choosing the accused developers' reference models, and found that the lag difference shifted by less than 0.3 months.

We also repeated the comparison and the methodology with each accused developer in ByteDance's place. For example, we compared Moonshot's 2026 models with models from other accused developers (i.e. released within 60 days before or after each Moonshot model) in the same way we did for ByteDance. These lag differences range from −2.5 to +2.1 months, even though all of these developers are accused of distilling. Because ByteDance's difference of −0.3 months falls inside the range, ByteDance's lag differs from the accused developers' lag no more than the accused developers differ from each other.

Seed 2.0 Pro (released 14 February 2026) is estimated to trail the US frontier by 6.3 months, which means it leads six of seven models released by accused developers within 60 days before or after it. Those six models trailed the US frontier by 7.2 to 9.6 months, about 0.9 to 3.2 months behind Seed 2.0 Pro. Seed 2.1 Pro (released 23 June 2026) is estimated to trail the US frontier by 8.0 months; of the nine accused-developer models released within 60 days before or after it, Seed 2.1 Pro trails all five released after it and one released before it, Qwen3.7-Max, and is about level with GLM-5.2. Those five later models trailed the US frontier by 3.6 to 7.1 months, about 1.0 to 4.5 months ahead of Seed 2.1 Pro.

Seed 2.1 Pro would trail the average of its reference models by about 1.9 months if MiniMax-M3 and DeepSeek-V4-Pro were left out; MiniMax-M3 trails the US frontier by about 12.0 months and DeepSeek-V4-Pro trails by about 10.4 months, and the two models are the only two of the nine accused models Seed 2.1 Pro leads by more than 0.2 months. Compared with the best model in each 60-day respective window, Seed 2.0 Pro trails Moonshot's Kimi K2.5 by 0.1 months; Seed 2.1 Pro trails Moonshot's Kimi K3 by 4.5 months. Kimi K3 was released 23 days after Seed 2.1 Pro, and no US model raised the US frontier between the two releases, so both models are measured against GPT-5.5 Pro's score of 163.11. If we instead credit Seed 2.1 Pro for its earlier release at the US frontier's average rate of 1.35 points per month, Seed 2.1 Pro trails Kimi K3 by about 3.7 months. We compare Kimi K3 with Seed 2.1 Pro because ByteDance released no newer flagship text model before 1 November 2026 (Appendix~\ref{app:B}, Table~\ref{tab:5}). In simulations with no distillation effect, in which each model's lag is drawn at random from the spread of lags estimated in Table~\ref{tab:8}, the best of the seven or nine models released within 60 days of each ByteDance model is expected to trail the US frontier by 2.7 to 3.0 months less than the average of those models. Our main comparison therefore uses the average lag of the accused developers' new-best models rather than the lag of the best one. On average, ByteDance's two models trail the best accused-developer model by 2.3 months, which is less than the 2.7 to 3.0 months that the simulations produce with no distillation effect.

In comparison with DeepSeek (Section~\ref{sec:6.3}), DeepSeek-V4-Pro trails the US frontier by 10.4 months, far more than its other two models, which trail by 6.7 months on average. DeepSeek-V4-Pro was released exactly 60 days before Seed 2.1 Pro, which is right at the edge of the comparison window following our methodology. When leaving out DeepSeek-V4-Pro, DeepSeek's average lag from the US frontier lowers from 7.9 to 6.7 months, so each estimate of δ + o in Section~\ref{sec:6.3} rises by 1.2 months. Measured instead by the months since a US model first reached the same score, Seed 2.1 Pro is 0.9 months ahead of DeepSeek's three models.

The simulations behind the robustness check above on the best reference model draw lags for seven or nine models from the fitted distribution with no distillation effect, using the variance components estimated on Epoch's data of 1 November 2026, and record how far the best of them falls below their average. The change test below uses the same variance components, and the self-reporting correction cancels in the change.

To measure distillation's benefit relative to capability increase in the US frontier, we compare the change in ByteDance's lag between its two releases with the change in the accused developers' average lag over the same months. Between the release of Seed 2.0 Pro on 14 February 2026 and the release of Seed 2.1 Pro on 23 June 2026, GPT-5.4 Pro and GPT-5.5 Pro raised the US frontier by 6.57 ECI points, and ByteDance's estimated ECI score rose by 4.31 points. Thus, as the gap grew by 2.26 ECI points, fixing for 1.35 points per month would mean ByteDance's lag grew by 1.68 months. Comparatively, the average lag of the accused developers' reference models fell by 0.55 months, from 7.79 months in the Seed 2.0 Pro window to 7.24 months in the Seed 2.1 Pro window (Table~\ref{tab:9}). Therefore, ByteDance's lag difference increased by 2.23 months between the two windows. To note, the 4.04-point correction and ByteDance's other advantages (represented as c) do not affect this change, because it would in theory shift ByteDance's two releases by the same amount. The change has a standard error of about 2.9 months (variance components in Table~\ref{tab:8}), so its 95\% interval of −3.5 to +8.0 months includes zero. The rise in the US frontier, however, is only a proxy for the capabilities available to distill, given GPT-5.4 Pro and GPT-5.5 Pro were not among the teacher-models identified in the 2026 accusations.

A stable organizational weakness o also cancels in this change, although ByteDance's organization changed in this period (Section~\ref{sec:6.4}). If product focus caused much of ByteDance's lag, the lag difference should have fallen with Seed 2.1, the first release that, according to ByteDance's model card, puts complex needs ahead of general usage \cite{seed2026a}. It rose instead, but its 95\% interval includes a fall of 3.5 months, so the change cannot separate product focus from the other explanations.

\begingroup\footnotesize

\begin{longtable}[]{@{}
  >{\raggedright\arraybackslash}p{(\columnwidth - 4\tabcolsep) * \real{0.5420}}
  >{\raggedright\arraybackslash}p{(\columnwidth - 4\tabcolsep) * \real{0.1022}}
  >{\raggedright\arraybackslash}p{(\columnwidth - 4\tabcolsep) * \real{0.3557}}@{}}
\caption[]{Variance components of the two-model average lag difference, in squared months, on Epoch's data of 1 November 2026.}\label{tab:8}\tabularnewline
\toprule\noalign{}
\begin{minipage}[b]{\linewidth}\raggedright
\textbf{Component}
\end{minipage} & \begin{minipage}[b]{\linewidth}\raggedright
\textbf{Variance}
\end{minipage} & \begin{minipage}[b]{\linewidth}\raggedright
\textbf{Shrinks with more ByteDance releases?}
\end{minipage} \\
\midrule\noalign{}
\endfirsthead
\toprule\noalign{}
\begin{minipage}[b]{\linewidth}\raggedright
\textbf{Component}
\end{minipage} & \begin{minipage}[b]{\linewidth}\raggedright
\textbf{Variance}
\end{minipage} & \begin{minipage}[b]{\linewidth}\raggedright
\textbf{Shrinks with more ByteDance releases?}
\end{minipage} \\
\midrule\noalign{}
\endhead
\bottomrule\noalign{}
\endlastfoot
ByteDance developer effect, τ² & 0.63 & No \\
Within-developer release noise, σ²/2 & 1.77 & Yes (σ²/k) \\
Reference window means and error in ByteDance's estimated ECI & 1.62 & Partly \\
Total & 4.02 & SE 2.01 months \\
\end{longtable}

\endgroup

\begingroup\footnotesize

\begin{longtable}[]{@{}
  >{\raggedright\arraybackslash}p{(\columnwidth - 8\tabcolsep) * \real{0.3909}}
  >{\raggedright\arraybackslash}p{(\columnwidth - 8\tabcolsep) * \real{0.1162}}
  >{\raggedright\arraybackslash}p{(\columnwidth - 8\tabcolsep) * \real{0.0798}}
  >{\raggedright\arraybackslash}p{(\columnwidth - 8\tabcolsep) * \real{0.2167}}
  >{\raggedright\arraybackslash}p{(\columnwidth - 8\tabcolsep) * \real{0.1965}}@{}}
\caption[]{The accused developers' new-best models in each 60-day reference window, and ByteDance's lags under each correction. Months of US progress use 1.35 ECI points per month, and d is ByteDance's lag minus the reference mean. Sources: ByteDance's model cards \cite{seed2026,seed2026a}, Epoch AI's ECI scores \cite{epoch2026a} and our estimates.}\label{tab:9}\tabularnewline
\toprule\noalign{}
\begin{minipage}[b]{\linewidth}\raggedright
\textbf{Model}
\end{minipage} & \begin{minipage}[b]{\linewidth}\raggedright
\textbf{Release}
\end{minipage} & \begin{minipage}[b]{\linewidth}\raggedright
\textbf{ECI}
\end{minipage} & \begin{minipage}[b]{\linewidth}\raggedright
\textbf{ECI points behind the US frontier}
\end{minipage} & \begin{minipage}[b]{\linewidth}\raggedright
\textbf{Months of US progress}
\end{minipage} \\
\midrule\noalign{}
\endfirsthead
\toprule\noalign{}
\begin{minipage}[b]{\linewidth}\raggedright
\textbf{Model}
\end{minipage} & \begin{minipage}[b]{\linewidth}\raggedright
\textbf{Release}
\end{minipage} & \begin{minipage}[b]{\linewidth}\raggedright
\textbf{ECI}
\end{minipage} & \begin{minipage}[b]{\linewidth}\raggedright
\textbf{ECI points behind the US frontier}
\end{minipage} & \begin{minipage}[b]{\linewidth}\raggedright
\textbf{Months of US progress}
\end{minipage} \\
\midrule\noalign{}
\endhead
\bottomrule\noalign{}
\endlastfoot
\emph{Seed 2.0 Pro (14 Feb 2026): reference set, n = 7} & & & & \\
GLM-4.7 & 2025-12-22 & 143.65 & 12.9 & 9.56 \\
Kimi K2.5 & 2026-01-27 & 148.11 & 8.4 & 6.25 \\
GLM-5 & 2026-02-11 & 145.79 & 10.7 & 7.97 \\
MiniMax-M2.5 & 2026-02-12 & 146.68 & 9.9 & 7.31 \\
Qwen3.5 397B-A17B & 2026-02-13 & 146.85 & 9.7 & 7.19 \\
Qwen 3.6 Plus & 2026-03-31 & 147.81 & 12.0 & 8.90 \\
GLM-5.1 & 2026-04-07 & 149.88 & 9.9 & 7.37 \\
Reference mean & & & & 7.79 \\
Seed 2.0 Pro, raw (152.03) & & 152.03 & 4.5 & 3.35 \\
Seed 2.0 Pro, 14-model correction (147.99) & & 147.99 & 8.5 & 6.34 \\
Seed 2.0 Pro, US-only correction (147.08) & & 147.08 & 9.5 & 7.02 \\
\(d\): raw / 14-model / US-only & & & & −4.45 / −1.45 / −0.78 \\
\emph{Seed 2.1 Pro (23 Jun 2026): reference set, n = 9} & & & & \\
DeepSeek-V4-Pro & 2026-04-24 & 149.13 & 14.0 & 10.37 \\
Qwen3.7-Max & 2026-05-19 & 154.22 & 8.9 & 6.59 \\
MiniMax-M3 & 2026-06-01 & 146.92 & 16.2 & 12.01 \\
GLM-5.2 & 2026-06-16 & 152.07 & 11.0 & 8.19 \\
Kimi K3 & 2026-07-16 & 158.33 & 4.8 & 3.55 \\
DeepSeek V4 Flash 0731 & 2026-07-31 & 154.94 & 9.5 & 7.07 \\
Qwen 3.8 Max & 2026-08-02 & 157.98 & 6.5 & 4.81 \\
DeepSeek V4 Pro 0813 & 2026-08-13 & 155.87 & 8.6 & 6.38 \\
GLM-5.3 & 2026-08-14 & 156.17 & 8.3 & 6.16 \\
Reference mean & & & & 7.24 \\
Seed 2.1 Pro, raw (156.34) & & 156.34 & 6.8 & 5.02 \\
Seed 2.1 Pro, 14-model correction (152.30) & & 152.30 & 10.8 & 8.02 \\
Seed 2.1 Pro, US-only correction (151.39) & & 151.39 & 11.7 & 8.69 \\
\(d\): raw / 14-model / US-only & & & & −2.21 / +0.78 / +1.46 \\
\end{longtable}

\endgroup

\FloatBarrier
\section{Compute and capability per unit of compute}\label{app:E}

The compute conversion of Section~\ref{sec:5.5} regresses ECI scores on the base-10 logarithm of Epoch's training-compute estimate and on release date \cite{epoch2026a,epoch2026b}. Per tenfold increase in training compute, the slope is 7.36 ECI points across all 69 models (95\% CI 5.66 to 9.05); the slope is 4.78 when fixing for the 40 models of 2025 and 2026 (95\% CI 3.15 to 6.40) and is 10.90 when fixing for the 32 Chinese models alone (95\% CI 8.11 to 13.70). The confidence intervals in Table~\ref{tab:10} resample the accused developers as groups; because only four accused developers have compute estimates from publicly-available information, the intervals are thus less reliable than their width suggests. For example, reinforcement learning---which is mostly left out in compute estimates---algorithmic advances and small models trained on a developer's larger models would each raise capability per unit of compute without distillation. Conversely, factors like worse training data would lower it.

\begin{figure}[tbp]
\centering
\includegraphics[width=1.000\linewidth]{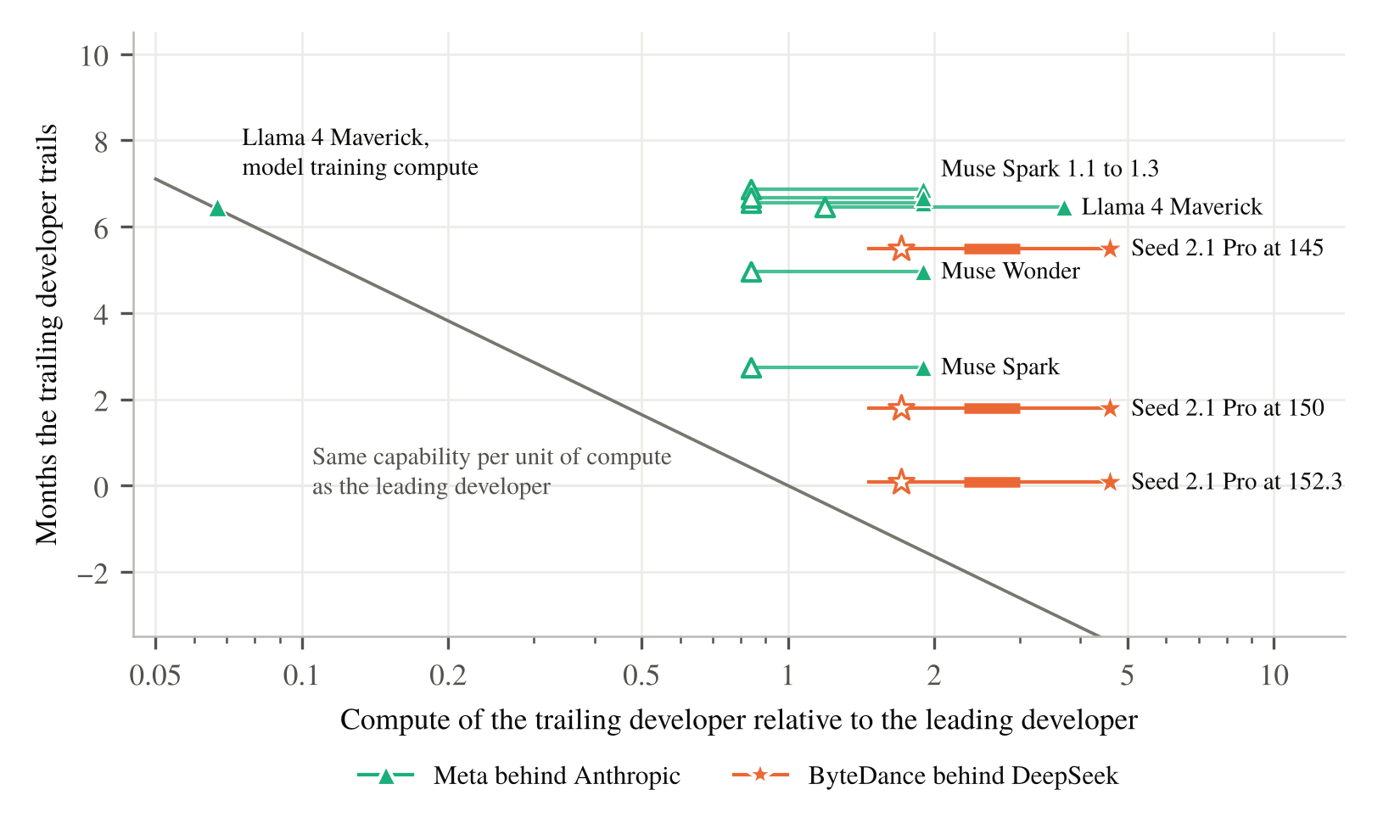}

\caption[]{Meta behind Anthropic and ByteDance behind DeepSeek, by compute ratio and gap (Section~\ref{sec:6}). The line marks where a trailing developer would sit if it got as much capability from each unit of compute as the leading developer, at 5.5 months of US progress per tenfold, so the height above the line is the part of the gap that compute does not explain. Meta's triangles use the compute its AI lab used (hollow) or the compute Meta owned (filled), and the triangle on the left uses the training compute of Llama 4 Maverick and Claude 3.7 Sonnet. ByteDance's bar spans the ratio of disclosed training runs, and its stars mark the ratio of chip orders to chip access in full (filled) and at Meta's lab share (hollow), at true scores of 152, 150 and 145. Sources: Epoch AI's chip data \cite{you2026,epoch2026}, ECI scores \cite{epoch2026a} and training-compute estimates \cite{epoch2026b}, estimates of DeepSeek's chips \cite{patel2025} and ByteDance's chip orders \cite{williams2024}, ByteDance's disclosed training run \cite{wan2025} and our estimates.}\label{fig:7}

\end{figure}

\begingroup\scriptsize

\begin{longtable}[]{@{}
  >{\raggedright\arraybackslash}p{(\columnwidth - 10\tabcolsep) * \real{0.2578}}
  >{\raggedright\arraybackslash}p{(\columnwidth - 10\tabcolsep) * \real{0.1136}}
  >{\raggedright\arraybackslash}p{(\columnwidth - 10\tabcolsep) * \real{0.1247}}
  >{\raggedright\arraybackslash}p{(\columnwidth - 10\tabcolsep) * \real{0.1424}}
  >{\raggedright\arraybackslash}p{(\columnwidth - 10\tabcolsep) * \real{0.1765}}
  >{\raggedright\arraybackslash}p{(\columnwidth - 10\tabcolsep) * \real{0.1848}}@{}}
\caption[]{Accused developers' models relative to US models with the same training compute and release date. Each figure is the accused developers' average ECI score minus the score the US curve predicts. In the two rows for the four large US labs restricted to models of at least 10\textsuperscript{24} FLOP or to new-best models, the restriction applies to the US models only, and restricting the accused developers' models as well gives +2.6 points (1.9 months) and +3.3 points (2.5 months). In the other restricted rows, it applies to both groups. Sources: \cite{epoch2026a,epoch2026b} and our estimates.}\label{tab:10}\tabularnewline
\toprule\noalign{}
\begin{minipage}[b]{\linewidth}\raggedright
\textbf{US models used to fit the curve}
\end{minipage} & \begin{minipage}[b]{\linewidth}\raggedright
\textbf{US models}
\end{minipage} & \begin{minipage}[b]{\linewidth}\raggedright
\textbf{Slope (ECI per tenfold)}
\end{minipage} & \begin{minipage}[b]{\linewidth}\raggedright
\textbf{Accused, 2024}
\end{minipage} & \begin{minipage}[b]{\linewidth}\raggedright
\textbf{Accused, 2025 and 2026 (95\% CI)}
\end{minipage} & \begin{minipage}[b]{\linewidth}\raggedright
\textbf{Months of US progress, 2025 and 2026}
\end{minipage} \\
\midrule\noalign{}
\endfirsthead
\toprule\noalign{}
\begin{minipage}[b]{\linewidth}\raggedright
\textbf{US models used to fit the curve}
\end{minipage} & \begin{minipage}[b]{\linewidth}\raggedright
\textbf{US models}
\end{minipage} & \begin{minipage}[b]{\linewidth}\raggedright
\textbf{Slope (ECI per tenfold)}
\end{minipage} & \begin{minipage}[b]{\linewidth}\raggedright
\textbf{Accused, 2024}
\end{minipage} & \begin{minipage}[b]{\linewidth}\raggedright
\textbf{Accused, 2025 and 2026 (95\% CI)}
\end{minipage} & \begin{minipage}[b]{\linewidth}\raggedright
\textbf{Months of US progress, 2025 and 2026}
\end{minipage} \\
\midrule\noalign{}
\endhead
\bottomrule\noalign{}
\endlastfoot
Four large US labs, all models & 22 & 7.19 & −0.5 & +3.5 (−0.7 to +6.8) & 2.6 \\
Four large US labs, at least 10\textsuperscript{24} FLOP & 15 & 6.10 & −1.5 & +2.7 (−1.1 to +6.7) & 2.0 \\
Four large US labs, new-best models & 16 & 7.01 & −0.9 & +3.2 (−1.2 to +7.1) & 2.4 \\
All US models & 35 & 7.39 & +0.4 & +5.4 (+1.3 to +8.1) & 4.0 \\
All US models except Phi & 31 & 8.29 & +2.4 & +6.1 (+2.0 to +8.6) & 4.5 \\
Same, without code-specialized models & 28 & 7.56 & +3.6 & +6.0 (+2.0 to +8.7) & 4.4 \\
Same, at least 10\textsuperscript{24} FLOP & 19 & 5.83 & +2.0 & +4.6 (+0.9 to +6.7) & 3.4 \\
Same, new-best models & 23 & 8.05 & +5.2 & +7.1 (+2.3 to +10.2) & 5.2 \\
Same, compute estimates not labeled speculative & 28 & 8.26 & +2.6 & +6.3 (+1.9 to +9.2) & 4.7 \\
\end{longtable}

\endgroup

\end{document}